\documentclass[a4paper,fleqn]{cas-dc}

\usepackage[numbers,sort&compress]{natbib}

\usepackage{algpseudocode}
\usepackage{algorithm}
\usepackage{graphicx}
\usepackage{textcomp}
\usepackage{multirow}
\usepackage{booktabs} 

\def\tsc#1{\csdef{#1}{\textsc{\lowercase{#1}}\xspace}}
\tsc{WGM}
\tsc{QE}

\begin{document}
\let\WriteBookmarks\relax
\def\floatpagepagefraction{1}
\def\textpagefraction{.001}

\shorttitle{}    

\shortauthors{}  

\title [mode = title]{HAT-RAG: A Hierarchical Agentic Retrieval-Augmented Generation Framework for Reliable Industrial Knowledge Question Answering}  



%

\author[1]{Hanqi Su}[orcid=0009-0008-6519-4236]

\cormark[1]


\ead{hanqisu@umd.edu}


\credit{Conceptualization, Methodology, Software, Validation, Formal analysis, Investigation, Visualization, Resources, Data Curation, Writing - Original Draft, Writing - Review \& Editing, Project administration}

\affiliation[1]{organization={Center for Industrial Artificial Intelligence, Department of Mechanical Engineering, University of Maryland},
            city={College Park},
            state={MD},
            postcode={20742}, 
            country={USA}}

\affiliation[2]{organization={Department of Computer Science, University of Maryland},
            city={College Park},
            state={MD},
            postcode={20742}, 
            country={USA}}

\author[1,2]{Chenrui Fan}[orcid=0000-0003-3183-2224]
\credit{Conceptualization, Methodology, Software, Validation, Formal analysis, Visualization, Writing - Original Draft, Writing - Review \& Editing}

\author[1]{Jay Lee}[orcid=0000-0002-4022-4274]
\credit{Conceptualization, Methodology, Writing - Review \& Editing, Project administration, Funding acquisition, Supervision}

\cortext[1]{Corresponding author}



\begin{abstract}
In modern manufacturing and industrial environments, engineers frequently need to consult large collections of technical documents to resolve domain-specific problems. This process demands significant time and expertise, becoming a major bottleneck for operational efficiency and workforce training. While large language models (LLMs) offer a promising interface for knowledge access, they often underperform on specialized industrial queries, cannot access external and proprietary domain-specific knowledge, and are prone to hallucination. These limitations highlight the need for personalized industrial knowledge systems that can effectively organize heterogeneous technical documents and deliver reliable, evidence-grounded answers. To this end, we propose HAT-RAG, a hierarchical agentic retrieval-augmented generation (RAG) framework that transforms unstructured document collections into a queryable knowledge base for industrial question answering (QA). It coordinates four specialized LLM agents to progressively organize documents, interpret queries, retrieve relevant content through coarse-to-fine filtering, and synthesize verified answers via iterative reasoning with cross-document evidence accumulation. The framework requires no additional model training or fine-tuning, facilitating its adaptation to different industrial knowledge domains. To support quantitative assessment of system reliability, an LLM-driven benchmark generation pipeline is developed for automated quality assessment with human-in-the-loop refinement. Experimental results on two complementary benchmarks, IndustrialQA covering diverse industrial systems and BioPrintQA focusing on 3D bioprinting, demonstrate that HAT-RAG outperforms existing RAG baselines, achieving accuracies of 96.00\% and 87.65\% and precisions of 97.06\% and 92.25\%, respectively.
\end{abstract}


\begin{highlights}
\item A hierarchical agentic retrieval-augmented generation framework for industrial QA
\item A Researcher agent for iterative search, verification, and cross-document accumulation
\item An LLM-driven pipeline generates QA benchmarks with human-in-the-loop refinement
\end{highlights}



\maketitle

\section{Introduction}
\label{sec:introduction}
In modern industrial and manufacturing environments, engineers, maintenance personnel, and operators routinely encounter technical problems that require consulting diverse knowledge sources, including research papers, technical reports, maintenance manuals, and operational guidelines~\cite{manesh2020knowledge,lu2018study,kang2026knowledge}. Locating relevant information from these heterogeneous document collections demands substantial time, domain expertise, and familiarity with specialized terminology and technical contexts~\cite{lu2018study,schlemitz2024approaches,hambarde2023information}. This knowledge retrieval bottleneck not only slows down problem resolution and decision-making but also imposes significant costs on workforce development, as new employees must acquire the specialized competence needed to navigate large domain-specific knowledge repositories~\cite{lee2025rethinking,ren2025industrial}. As the volume of technical documentation grows, the demand for efficient, reliable, and scalable knowledge retrieval systems has become increasingly critical.

Large language models (LLMs) have emerged as a promising paradigm for more effective and efficient knowledge access, where practitioners can directly pose questions and receive synthesized answers instead of manually searching through documents~\cite{hu2023survey,naveed2025comprehensive,singhal2025toward}. However, relying on general-purpose LLMs for industrial knowledge retrieval introduces critical limitations~\cite{wang2024factuality,lee2025rethinking}. First, since these models generate responses based on parametric knowledge learned during training, they often underperform on domain-specific industrial questions that require specialized technical understanding. Second, publicly available LLMs cannot access external and domain-specific proprietary information, such as internal reports, maintenance records, and operational procedures. These constitute a significant portion of the knowledge required for industrial problem-solving. Third, without grounding in source documents, LLMs are prone to producing plausible but factually incorrect responses, a phenomenon known as \emph{hallucination}~\cite{huang2025survey}, which poses unacceptable risks in safety-critical industrial domains.

These limitations point to a fundamental need: industry should build their own \emph{customizable knowledge systems} that can ingest domain-specific document collections and deliver reliable, evidence-grounded answers to practitioners. Retrieval-augmented generation (RAG) provides a foundation for such systems by retrieving relevant documents from an external knowledge base and incorporating them as contextual input for LLM-based answer generation~\cite{gao2023retrieval,fan2024survey}. However, existing RAG approaches face several challenges when applied to large and heterogeneous industrial corpora: coarse retrieval strategies often fail to locate the most relevant information among diverse documents; retrieved content may be noisy or insufficient to fully address complex technical queries; and a lack of a systematic mechanism to verify whether the generated answer is actually supported by retrieved evidence~\cite{gao2023retrieval,fan2024survey,arslan2024survey}. 

To this end, we propose \textbf{HAT-RAG}, a \textbf{H}ierarchical \textbf{A}gen\textbf{T}ic \textbf{R}etrieval-\textbf{A}ugmented \textbf{G}eneration framework designed as a reliable knowledge retrieval system for industrial question answering (QA). The design of HAT-RAG mirrors the workflow of a domain expert conducting a thorough literature review: first narrowing down relevant sources based on topic and metadata, then carefully reading and extracting evidence from selected documents, and finally cross-checking findings across multiple sources before drawing conclusions. This process is operationalized through four specialized LLM agents (\textbf{Extractor, Parser, Finder, Researcher}) that cooperate within a hierarchical agentic workflow to organize raw documents into a structured knowledge base, interpret user queries, perform coarse-to-fine retrieval, and synthesize verified answers through iterative evidence exploration and cross-document reasoning. Furthermore, recognizing that practical industrial adoption requires quantitative assessment of system reliability, an extendable LLM-driven benchmark generation pipeline is developed to support automated quality assessment with human-in-the-loop refinement. The framework is training-free, enabling direct deployment on domain-specific corpora without additional model fine-tuning.

Our contributions are as follows:

\begin{enumerate}

\item We propose HAT-RAG, a hierarchical agentic RAG framework that serves as a customizable industrial knowledge retrieval system. By coordinating four specialized LLM agents within a structured workflow, HAT-RAG transforms unstructured document collections into an organized, queryable knowledge base, enabling practitioners to obtain reliable, evidence-grounded answers through natural language queries without extensive manual document search.

\item We design a \textbf{Researcher} agent with an iterative evidence exploration and verification mechanism. The Researcher progressively explores candidate documents, generates and verifies candidate answers against retrieved evidence through self-checking, performs self-correction when inconsistencies are detected, and accumulates validated evidence across documents in a cross-document memory space, improving answer reliability over single-pass generation approaches.

\item We develop an LLM-driven QA benchmark generation pipeline that provides organizations with automated reliability diagnostics for their knowledge systems. This pipeline supports scalable benchmark construction with human-in-the-loop refinement, enabling quantitative assessment of system accuracy to support trustworthy industrial adoption.

\item We evaluate HAT-RAG on IndustrialQA, constructed using the proposed benchmark generation pipeline, achieving 96.00\% accuracy and 97.06\% precision. To further assess its cross-domain applicability, we evaluate HAT-RAG on BioPrintQA, an expert-developed bioprinting QA benchmark, achieving 87.65\% accuracy and 92.25\% precision. HAT-RAG outperforms the strongest baseline in accuracy by 18.36 and 15.20 percentage points on the two benchmarks, respectively.

\end{enumerate}

The rest of this article is organized as follows. Section~\ref{related work} introduces current research on LLM-based QA and RAG. Section~\ref{Methodology} presents the proposed HAT-RAG framework. Section~\ref{Experiment} and~\ref{Results and Analysis} provide the details of the experimental design and results. Finally, Section~\ref{Conclusion} concludes the article.

\section{Related Work}
\label{related work}

\subsection{LLM-Based Question Answering for Industrial Knowledge}

In recent years, LLMs have demonstrated strong capabilities in language understanding and reasoning~\cite{naveed2025comprehensive,ling2025domain}, providing a blueprint for addressing complex industrial QA tasks. Many recent studies have explored the use of LLM-based QA systems to support fast knowledge access in industrial domains~\cite{chkirbene2024large,zhu2025large,su2026rc}. For example, domain-oriented QA frameworks have been developed to integrate external knowledge bases with fine-tuned LLMs for professional decision support, showing that incorporating domain knowledge can significantly improve answer accuracy across specialized engineering tasks~\cite{zhou2025integrating,zhang2024knowledgeable,du2025llm}. Other studies investigate structured retrieval strategies and reasoning mechanisms to support complex industrial QA scenarios, such as curriculum-based retrieval for social manufacturing knowledge exploration~\cite{sun2025curriculum}, knowledge graph–enhanced LLM frameworks through prefix-tuning and retrieval augmentation for industrial fault diagnosis~\cite{peifeng2024joint}, and causal knowledge–guided reasoning models for quality defect analysis in aerospace manufacturing~\cite{zhou2024causalkgpt}. Multi-agent LLM frameworks have also been investigated for industrial knowledge transfer, integrating RAG and domain-specific tools to support manufacturing problem-solving~\cite{lee2025chat}. Moreover, an industrial large knowledge model (ILKM) framework has been proposed, which integrates domain-specific industrial knowledge with LLMs to support smart manufacturing applications and outlines guiding principles for developing industry-oriented knowledge models~\cite{lee2024unified}. Despite these advances, applying LLM-based QA in industrial settings still faces difficulties, including a lack of well-structured domain knowledge bases, the large and heterogeneous nature of industrial document collections, and the reliance of many existing systems on single-pass generation pipelines with limited retrieval and verification mechanisms. These make LLM-based systems struggle to reliably locate and verify evidence.

\subsection{LLM-Based Retrieval-Augmented Generation Framework Development in Industry}

Retrieval-augmented generation (RAG) has emerged as an effective approach to improve the factual reliability of LLM-based QA systems by retrieving relevant documents from external knowledge bases and generating reliable responses based on retrieved content~\cite{fan2024survey}. Early RAG approaches typically follow a two-stage pipeline consisting of document retrieval and answer generation, where retrieved passages are directly used as supporting context for the language model~\cite{lewis2020retrieval}. Subsequent studies have further improved the effectiveness of RAG systems by introducing optimization strategies across different stages of the retrieval pipeline. In the pre-retrieval stage, techniques such as query rewriting, query expansion, and metadata augmentation are applied to better align user queries with document collections~\cite{wang2023query2doc,ma2023query,fan2024survey}. In the post-retrieval stage, methods including document reranking, context filtering, redundancy removal, and evidence aggregation are introduced to improve the quality of contextual information provided to LLMs~\cite{yu2024rankrag,xu2024recomp,wang2024blendfilter}. Building on these developments, recent studies have explored RAG-based systems for industrial QA by integrating structured knowledge resources with various retrieval mechanisms. For instance, a retrieval optimization framework is proposed to improve document selection through semantic graph modeling and dynamic routing strategies, enabling more accurate filtering and reranking of candidate documents for manufacturing QA tasks~\cite{sun2025enhancing}. Hybrid RAG architectures that combine a knowledge graph with vector-based retrieval have also been investigated to improve domain-centric QA performance~\cite{wan2025empowering,xie2025intelligent}. In addition, specialized RAG systems have been developed to improve contextual reasoning in industrial environments. CP-RAG introduces a document categorization mechanism with targeted processing strategies to reduce distracting content for better answer generation~\cite{wang2026cp}, while RAG-IoE integrates knowledge graph search with vector-based retrieval to support context-aware information retrieval and decision assistance in Industry~5.0 IoT environments~\cite{arazzi2025rag}. Recent studies have further explored query-adaptive retrieval strategies to regulate the necessity and scope of external knowledge retrieval in smart manufacturing~\cite{zhou2026llm}. With the increasing adoption of agentic AI in manufacturing~\cite{ren2025ai}, multi-agent workflows integrating RAG and reasoning mechanisms have also been developed to support specialized manufacturing tasks, such as advanced planning and scheduling~\cite{li2026a4ps}. Although these approaches improve the relevance of retrieved knowledge, many existing systems still rely on relatively static retrieval-generation pipelines and lack systematic mechanisms for iterative evidence exploration and cross-document evidence accumulation. These limitations motivate the development of more advanced agentic RAG architectures that can support hierarchical retrieval, iterative reasoning, and evidence verification for reliable industrial QA.

\section{Methodology}
\label{Methodology}

\subsection{Overview of HAT-RAG Framework}

\begin{figure}[]
\centering
\includegraphics[width=\linewidth]{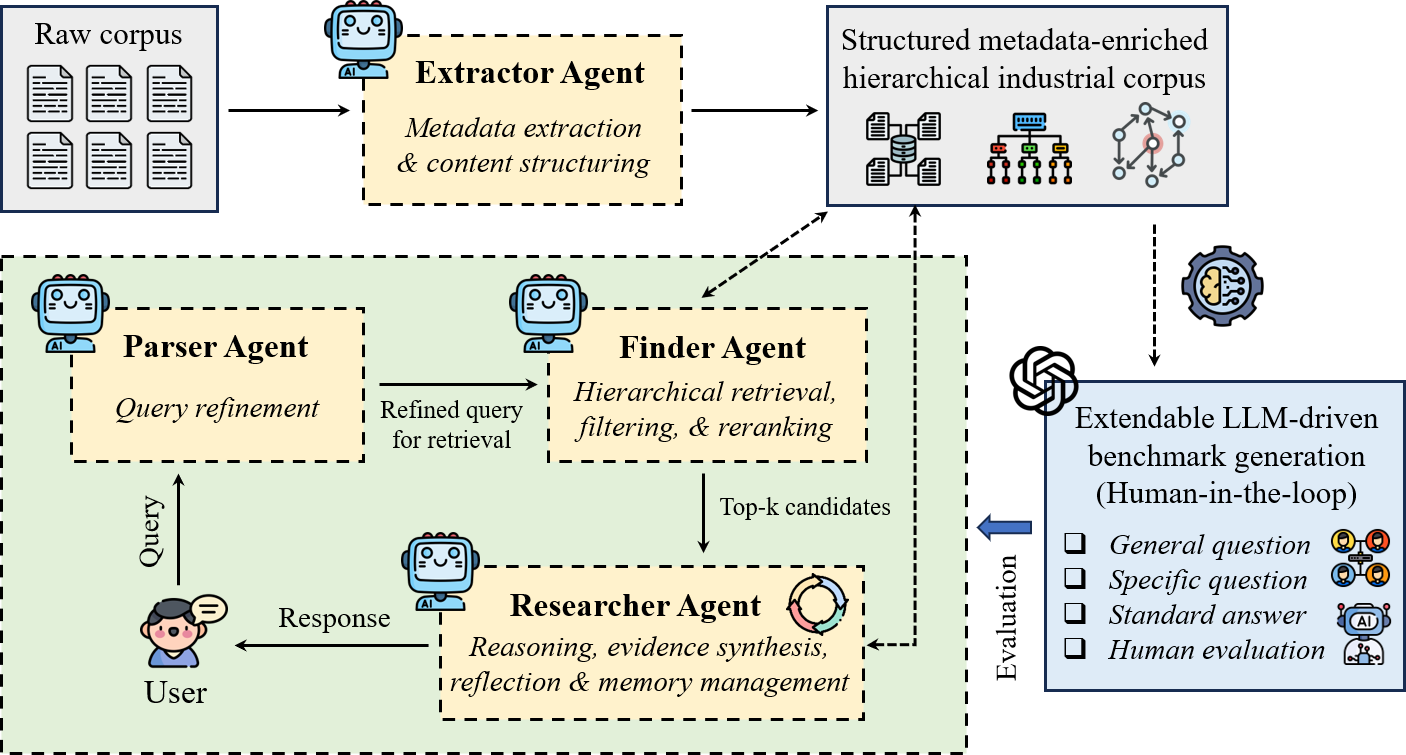}
\caption{Overall workflow of the proposed hierarchical agentic retrieval-augmented generation (HAT-RAG) framework.}
\label{TIR_Fig1}
\end{figure}

As illustrated in Fig.~\ref{TIR_Fig1}, the proposed HAT-RAG framework introduces a hierarchical agentic workflow in which multiple specialized LLM agents (\textbf{Extractor, Parser, Finder, Researcher}) cooperate to organize domain knowledge, interpret user queries, locate relevant information, and synthesize evidence-supported answers. The \textbf{Extractor} agent converts raw industrial documents into a structured metadata-enriched hierarchical corpus. The \textbf{Parser} agent analyzes user queries and produces structured conditions to guide downstream retrieval. The \textbf{Finder} agent then performs hierarchical retrieval through filtering and ranking to identify relevant candidate documents. Based on the retrieved candidates, the \textbf{Researcher} agent conducts iterative evidence exploration, reasoning, reflection, and memory update to synthesize answers supported by retrieved knowledge. The detailed workflow of each agent is further illustrated in Fig.~\ref{TIR_Fig2} and discussed in Sections III-B–III-E. In addition, an extendable LLM-driven benchmark generation pipeline with human-in-the-loop evaluation is designed to support systematic evaluation of the proposed framework (Fig.~\ref{TIR_Fig3}). Overall, this multi-agent architecture reduces hallucination and improves the reliability of QA over large industrial knowledge collections.

\subsection{Extractor Agent: Metadata-Enriched Corpus Construction}
\begin{figure*}[]
\centering
\scalebox{1.0}[1.0]{%
    \includegraphics[width=1.0\linewidth]{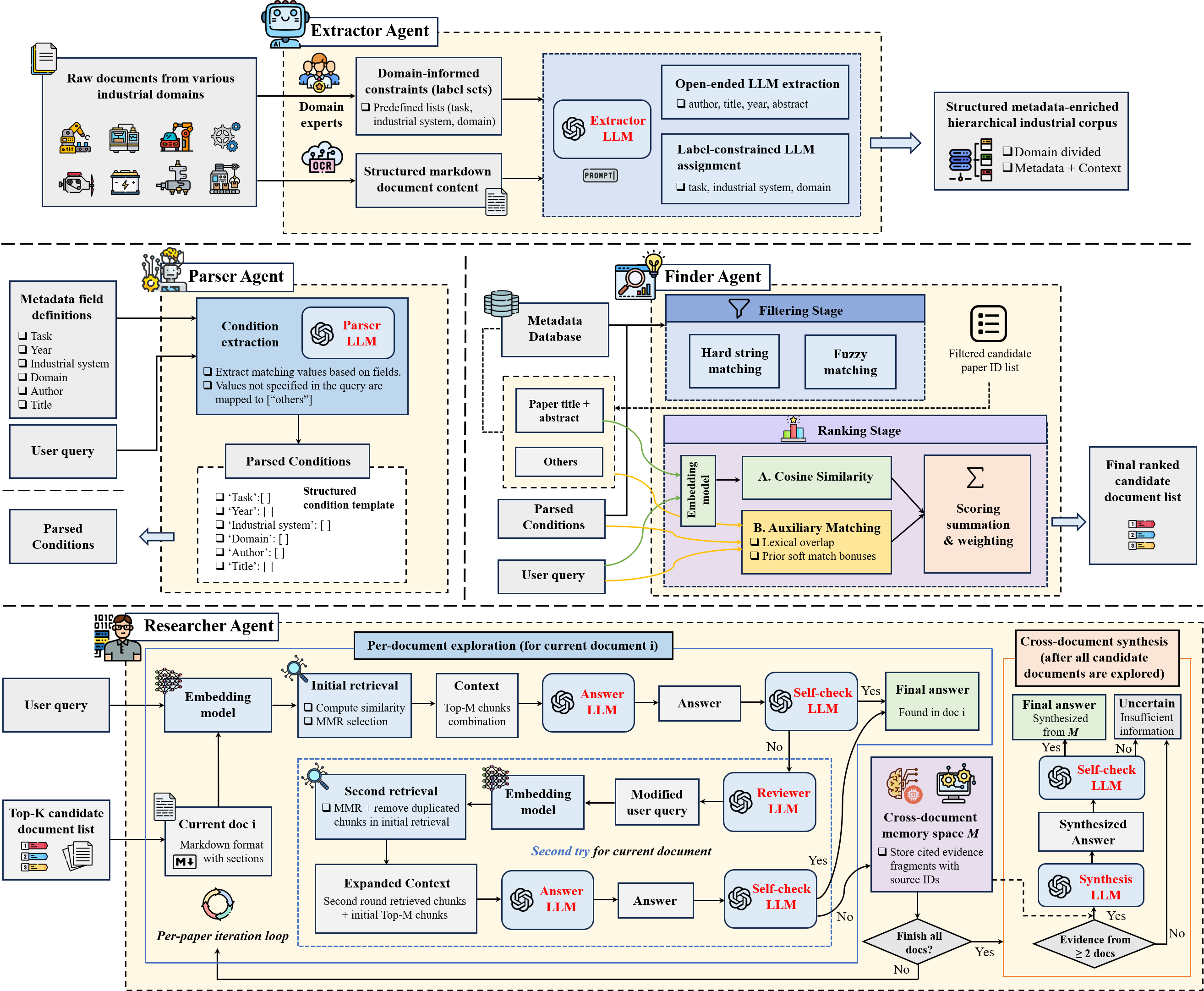}%
}
\caption{Detailed workflow of the HAT-RAG framework showing the internal operations of the Extractor, Parser, Finder, and Researcher agents.}
\label{TIR_Fig2}
\end{figure*}

Industrial knowledge sources such as technical reports, competition descriptions, and research papers often have heterogeneous formats and unstructured content. To enable effective knowledge retrieval and reasoning, the \textbf{Extractor} agent performs document organization and metadata extraction to construct a structured metadata-enriched hierarchical industrial corpus from raw industrial documents. As shown in Fig.~\ref{TIR_Fig2} (top), raw documents collected from multiple industrial domains are first converted into structured textual representations via document parsing, such as optical character recognition, while preserving section-level document structure and context. After document organization, the Extractor agent applies an LLM-based metadata extraction process to identify key bibliographic and contextual attributes. Two complementary extraction mechanisms are employed. First, \emph{Extractor LLM} performs open-ended metadata extraction to identify general bibliographic fields, including author, title, publication year, and abstract. These attributes provide basic bibliographic information and facilitate indexing of document collections. Second, given the document context and predefined domain-informed label sets, \emph{Extractor LLM} assigns domain-specific labels to each document, including task type, industrial system, and application domain. These label sets are defined by domain experts to ensure consistency and semantic alignment across the corpus. Formally, let $D=\{d_1, d_2, \ldots, d_N\}$ denote the set of collected documents. For each document $d_i$, the Extractor agent produces a structured representation $R(d_i)=\{M_i, C_i\}$, where 
\begin{equation}
\scalebox{0.85}{$\displaystyle
M_i= \{m_i^{task}, m_i^{year}, m_i^{system}, m_i^{domain}, m_i^{author}, m_i^{title}, m_i^{abstract}\}
$}
\end{equation}
denotes the extracted metadata, and 
\begin{equation}
C_i=\{s_{i1},s_{i2},\ldots,s_{iL_i}\}
\end{equation} 
denotes hierarchical document content where $s_{ij}$ is the $j$-th section of document $d_i$.

\subsection{Parser Agent: Query Understanding and Condition Extraction}

User questions are typically expressed in natural language and may contain implicit constraints related to task type, application domain, or publication information. Directly using such queries for retrieval may lead to ambiguous search results or inefficient exploration of the document corpus. After constructing the metadata-enhanced corpus, the \textbf{Parser} agent is responsible for interpreting user queries and transforming them into structured representations that guide the later retrieval process, as illustrated in Fig.~\ref{TIR_Fig2} (middle-left). Let $q$ denote a user query; the \emph{Parser LLM} analyzes the query and extracts structured conditions by acquiring or mapping relevant information to predefined metadata fields. The extracted information is represented as a structured condition vector:
\begin{equation}
\mathbf{c}(q) = \{c^{\text{task}}, c^{\text{year}}, c^{\text{system}}, c^{\text{domain}}, c^{\text{author}}, c^{\text{title}}\}
\end{equation}
where each element represents a structured query condition corresponding to a metadata attribute used for document retrieval.
If a particular attribute is not explicitly mentioned in the query, the value of that field is assigned to a default placeholder ("others"), indicating an unspecified condition. The resulting condition vector captures explicit constraints present in the query. In the end, the outputs of the Parser agent include both the structured condition vector $\mathbf{c}(q)$ and the original user query $q$, which are forwarded to the Finder agent for subsequent candidate filtering and document ranking.

\subsection{Finder Agent: Hierarchical Retrieval, Filtering, and Ranking}

After the Parser agent extracts structured query conditions, the Finder agent adopts a hierarchical retrieval strategy that combines metadata-based filtering with multi-signal relevance ranking to efficiently identify relevant documents. Fig.~\ref{TIR_Fig2} (middle-right) shows the two-stage retrieval process: a filtering stage followed by a ranking stage. The filtering stage first reduces the search space by leveraging the structured metadata fields extracted by the Parser agent. Specifically, the structured condition vector $\mathbf{c}(q)$ is matched against the metadata database derived from the Extractor agent. Two matching strategies are employed. Hard string matching enforces exact matches for ``task'', ``year'', ``industrial system'', and ``domain'', while fuzzy matching allows approximate matches for ``author'' and ``title'' when slight variations exist in field values. Fields assigned the placeholder ``others'' are excluded from the corresponding filtering constraints to accommodate unspecified attributes. The filtering process requires all applicable field-level conditions to be satisfied, while allowing any one of multiple values within the same field to match. Through this filtering process, a reduced candidate set of documents is produced.

After candidate filtering, the Finder agent performs document ranking to determine the most relevant documents for the given query $q$. The ranking stage integrates a primary semantic relevance signal and an auxiliary matching signal derived from document metadata and textual content. For a candidate paper $d_i$, let $x_i=[t_i;a_i]$ denote the concatenated paper title and abstract, $M_i$ be its extracted metadata, and $\mathbf{c}(q)$ be the parsed conditions. First, the semantic similarity score $S_{\mathrm{sem}}$ measures the relevance between the user query and document text (paper title and abstract) using cosine similarity between embedding vectors:
\begin{equation}
S_{\mathrm{sem}}(q, x_i) = \cos(e_q, e_{x_i})
\end{equation}
where $e_q$ and $e_{x_i}$ denote the embedding representations of the query and the document text, respectively. Second, an auxiliary matching score is introduced to complement semantic similarity. This score combines two lightweight signals: lexical overlap between the query and the document text, and prior soft matching bonuses derived from the alignment between parsed query conditions and document metadata. The lexical overlap score is defined as
\begin{equation}
S_{\mathrm{lex}}(q, x_i) = \frac{|T_q \cap T_{x_i}|}{|T_q|}
\end{equation}
where $T_q$ and $T_{x_i}$ represent the token sets of the query and the document text. The prior soft matching score is defined as
\begin{equation}
S_{\mathrm{prior}}(c(q), M_i) = \sum_k w_k \, \phi(c_k, m_i^k)
\end{equation}
where $w_k$ denotes the importance weight of the $k$-th metadata field, and $\phi(c_k, m_i^k)$ is a matching function that evaluates the alignment between the parsed query condition $c_k$ and the corresponding metadata value $m_i^k$, allowing either exact or fuzzy matches. The weights are predefined as small heuristic bonuses to supplement semantic relevance without dominating the overall ranking. Slightly higher weights are assigned to ``author'' and ``title'' because they provide more document-specific information than other metadata attributes. The overall auxiliary matching score is then written as
\begin{equation}
S_{\mathrm{aux}}(d_i, q) = S_{\mathrm{lex}}(q, x_i) + S_{\mathrm{prior}}(c(q), M_i)
\end{equation}
Therefore, the final relevance score for candidate document $d_i$ is computed as
\begin{equation}
S(d_i, q) = S_{\mathrm{sem}}(q, x_i) + \alpha S_{\mathrm{aux}}(d_i, q)
\end{equation}
where $\alpha$ controls the relative contribution of the auxiliary matching signal. Based on the aggregated score $S(d_i,q)$, candidate documents are ranked in descending order. The Finder agent then returns the top-$K$ ranked documents as the candidate document set, which will be forwarded to the Researcher agent to answer questions.

\subsection{Researcher Agent: Iterative Evidence Exploration, Verification, Correction, and Memory-Augmented Reasoning}

Finally, the Researcher agent performs detailed evidence exploration, reasoning, self-reflection, self-correction, and memory update across the top-$K$ candidate documents returned by the Finder agent in order to generate supported answers or determine that the answer remains uncertain. As illustrated in Fig.~\ref{TIR_Fig2} (bottom), the reasoning process follows a per-document exploration loop over the ranked candidate documents. The process starts from the highest-ranked document and proceeds sequentially through the candidate list. For a candidate document $d_i$, an embedding model is used to embed the user query $q$ and the document sections $s_{ij}$ contained in $C_i$ and computes the semantic similarity:
\begin{equation}
Sim(q,s_{ij})=\cos(\mathbf{e}_q,\mathbf{e}_{s_{ij}})
\end{equation} 
where $\mathbf{e}_q$ and $\mathbf{e}_{s_{ij}}$ denote the embedding representations of the query and section, respectively. To balance relevance and diversity during section selection, maximal marginal relevance (MMR) is applied:
\begin{equation}
\text{MMR}(s)=\lambda Sim(s,q)-(1-\lambda)\max_{s' \in S}Sim(s,s')
\end{equation} 
where $S$ denotes the set of previously selected sections within the current document and $\lambda$ controls the trade-off between relevance to the query and diversity among selected sections. The top-$M$ sections are then selected and concatenated to form the initial contextual evidence for answer generation. 

Given the constructed context, an \emph{Answer LLM} generates an initial candidate response. Instead of directly returning this response, the Researcher agent applies a verification step using a \emph{Self-check LLM}. This module evaluates whether the generated answer is supported by the retrieved document context. If the answer is verified as consistent with the supporting evidence, the answer is accepted as a document-level result. If the verification step detects insufficient or inconsistent evidence, a refinement process is initiated for the current document. A \emph{Reviewer LLM} analyzes the current reasoning state to identify which parts of the query have already been addressed and which information is still missing. Based on this analysis, the reviewer generates a modified query that focuses on retrieving the missing evidence. Using this modified query, the system performs a second retrieval step within the same document to obtain additional sections while removing duplicated chunks from the initial retrieval. The newly retrieved sections are combined with the initial context to form an expanded context, which is then provided to \emph{Answer LLM} along with the original query to regenerate the answer, followed by another verification step using \emph{Self-check LLM}. If the second verification still fails, the system updates a cross-document memory space $\mathcal{M}$ with available evidence fragments extracted from the original document sections cited in the intermediate answer, along with their source document identifiers and the intermediate answer. The system then proceeds to the next candidate document and repeats the exploration process.
If no individual document provides a verified answer, the Researcher agent attempts cross-document synthesis after exploring all candidate documents, provided that the memory contains evidence from at least two distinct documents. A \emph{Synthesis LLM} generates a candidate answer using the accumulated evidence fragments, which is subsequently evaluated by a \emph{Self-check LLM} against the same evidence. If the synthesized answer passes verification, it is returned as the final answer. Otherwise, the system returns the last available intermediate response, if any, with an uncertain status, indicating that a sufficiently supported answer could not be established. The overall reasoning procedure of the Researcher agent is summarized in Algorithm~\ref{alg:researcher}.

\begin{algorithm}[]
\caption{Researcher Agent Reasoning Procedure}
\label{alg:researcher}
\small
\textbf{Input:} Ranked candidate document list $\{d_1,\ldots,d_K\}$, user query $q$ \\
\textbf{Output:} Final answer $a^\ast$ or \textit{uncertain}
\begin{algorithmic}[1]
\State Initialize cross-document memory $\mathcal{M} \leftarrow \emptyset$
\For{each document $d_i$ in the ranked list}
    \State Compute embeddings for document sections $C_i$ and query $q$
    \State Rank sections by cosine similarity and select top-$M$ sections via MMR to construct initial context $C_i^{(1)}$
    \State Generate initial answer: $a_i^{(1)} \leftarrow \text{Answer LLM}(q, C_i^{(1)})$
    \State Verify answer: $r_i^{(1)} \leftarrow \text{Self-check LLM}(a_i^{(1)}, C_i^{(1)})$
    \If{$r_i^{(1)}$ indicates supported}
        \State \Return $a_i^{(1)}$
    \Else
        \State Refine query: $q_i' \leftarrow \text{Reviewer LLM}(q, C_i^{(1)}, a_i^{(1)})$
        \State Retrieve additional sections using $q_i'$ and combine with $C_i^{(1)}$ to construct expanded context $C_i^{(2)}$
        \State $a_i^{(2)} \leftarrow \text{Answer LLM}(q, C_i^{(2)})$
        \State $r_i^{(2)} \leftarrow \text{Self-check LLM}(a_i^{(2)}, C_i^{(2)})$
        \If{$r_i^{(2)}$ indicates supported}
            \State \Return $a_i^{(2)}$
        \Else
            \State Update $\mathcal{M}$ with evidence fragments from cited original sections of $d_i$, source IDs, and intermediate answer
        \EndIf
    \EndIf
\EndFor
\State Let $\mathcal{M}_{\mathrm{evidence}}$ denote accumulated evidence fragments in $\mathcal{M}$
\If{$\mathcal{M}$ contains evidence from at least two distinct documents}
    \State $a_{\mathrm{syn}} \leftarrow \text{Synthesis LLM}(q, \mathcal{M}_{\mathrm{evidence}})$
    \State $r_{\mathrm{syn}} \leftarrow \text{Self-check LLM}(a_{\mathrm{syn}}, \mathcal{M}_{\mathrm{evidence}})$
    \If{$r_{\mathrm{syn}}$ indicates supported}
        \State \Return $a_{\mathrm{syn}}$
    \EndIf
\EndIf
\State \Return last available intermediate answer, if any, with \textit{uncertain} status
\end{algorithmic}
\end{algorithm}

\subsection{LLM-Driven Question Answering Benchmark Generation Pipeline}

\begin{figure}[]
\centering
\includegraphics[width=\linewidth]{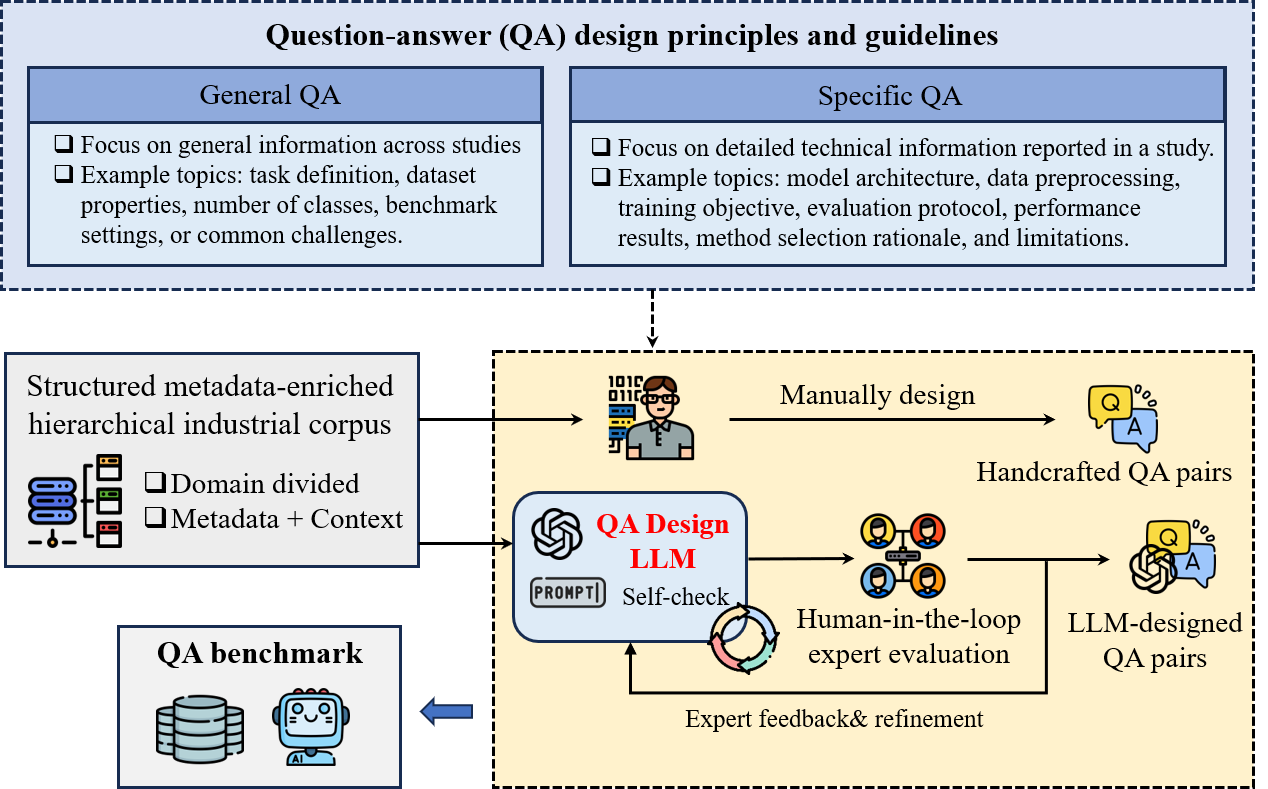}
\caption{LLM-driven question–answer benchmark generation pipeline.}
\label{TIR_Fig3}
\end{figure}

To evaluate the proposed HAT-RAG framework, an extendable LLM-driven QA benchmark generation pipeline is developed, as shown in Fig.~\ref{TIR_Fig3}. Two types of QA tasks are designed following predefined QA design guidelines. General QA focuses on high-level information commonly reported across studies, such as task definitions, dataset properties, benchmark settings, and common challenges. Specific QA targets detailed technical information within individual studies, including model architecture, data preprocessing strategies, training objectives, evaluation protocols, performance results, and reported limitations. These two categories enable evaluation of both broad and detailed technical information retrieval. Based on the structured industrial corpus, QA pairs are generated through a hybrid process. Domain experts first create a small number of seed QA examples to define the expected format and difficulty level. A dedicated \emph{QA Design LLM} then generates additional candidate QA pairs using document content and metadata as contextual guidance. During generation, a self-check mechanism is applied to verify that the generated answers remain consistent with the supporting document context. Human experts further review generated QA pairs to ensure correctness and clarity. Expert feedback is used to refine the generation prompts and improve the quality of subsequent QA construction. The resulting QA dataset serves as the evaluation benchmark for assessing HAT-RAG's retrieval accuracy and reasoning capabilities.

\section{Experiment}
\label{Experiment}

\subsection{IndustrialQA Benchmark Dataset}
\begin{figure}[]
\centering
\includegraphics[width=\linewidth]{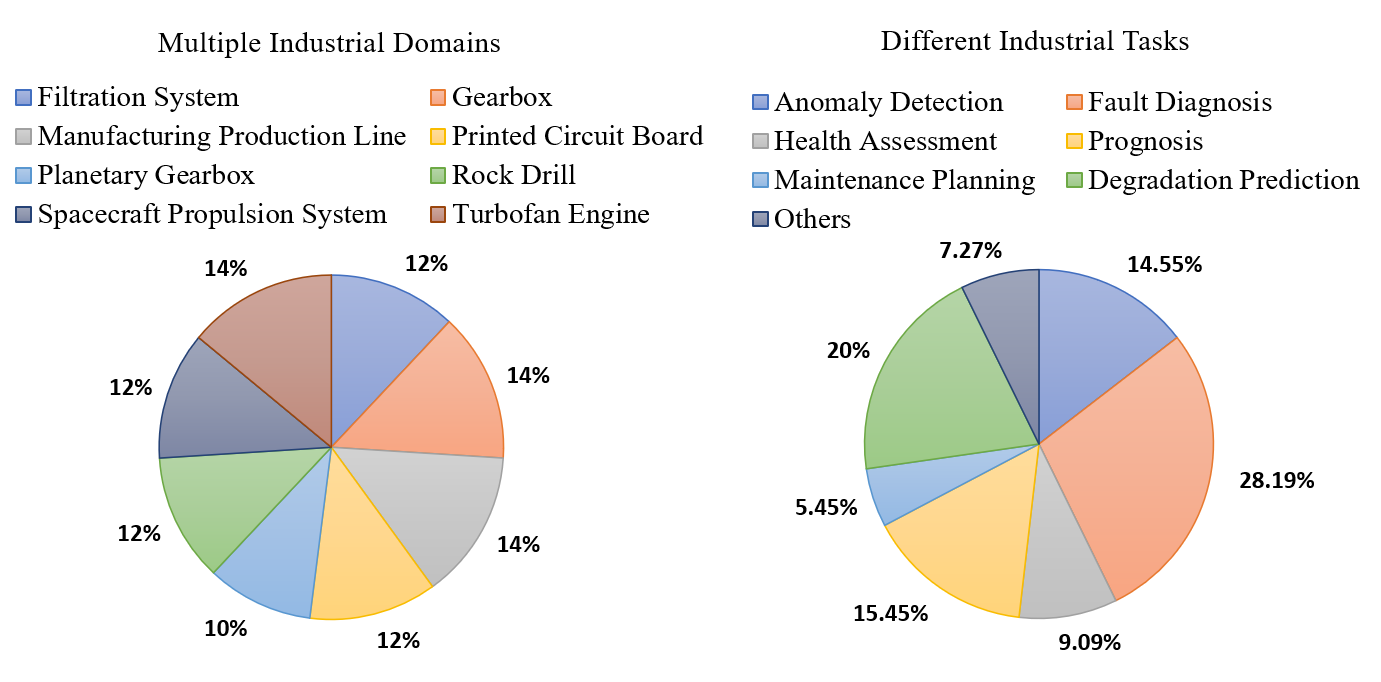}
\caption{Industrial corpus composition. Left: distribution of documents across industrial domains. Right: distribution of documents across industrial tasks.}
\label{TIR_Fig4}
\end{figure}

Initially, 50 documents from multiple industrial domains form the original industrial corpus, covering a range of representative industrial systems, such as filtration systems, manufacturing production lines, printed circuit boards, gearboxes, rock drills, spacecraft propulsion systems, and turbofan engines~\cite{su2024machine}. Across these domains, the corpus involves various industrial tasks such as anomaly detection, fault diagnosis, health assessment, prognosis, and maintenance planning. The distributions of source documents across industrial domains and tasks are illustrated in Fig.~\ref{TIR_Fig4}.

To evaluate the proposed framework, an industrial QA benchmark, referred to as \textbf{IndustrialQA}, is constructed based on the LLM-driven QA generation pipeline described in Section~\ref{Methodology}-F. A total of 550 QA pairs are selected, including 402 specific questions and 148 general questions. Table~\ref{tab:industrialqa_examples} presents representative questions and answers from both categories across different technical topics, illustrating the diversity of information requirements covered by the benchmark. All questions are open-ended, and answers are generated based on evidence gathered from the corpus. Each QA item in the benchmark can be represented as $(\textit{doc\_id}_i, q_i, a_i)$, where $\textit{doc\_id}_i$ represents the associated document identifier, $q_i$ denotes the question, and $a_i$ represents the ground-truth answer.

\subsection{BioPrintQA Benchmark Dataset}

To further evaluate HAT-RAG in a specific industrial domain, we constructed \textbf{BioPrintQA}, a benchmark focused on three-dimensional (3D) bioprinting. As an advanced additive manufacturing technology, bioprinting involves diverse technical knowledge related to biomaterial development, process engineering, biological construct fabrication, and biological applications~\cite{huang2026bioprint}. BioPrintQA comprises a larger, domain-focused corpus of 200 research publications, together with 421 manually constructed QA pairs. Each question is associated with a source document and a manually verified reference answer. The questions cover diverse technical topics and information requirements, ranging from factual retrieval of material compositions and process parameters to explanations of manufacturing principles, experimental methods and results, and synthesis of technical information across different aspects of bioprinting. Unlike IndustrialQA, which employs LLM-assisted QA generation using document content and metadata as contextual guidance, BioPrintQA was constructed entirely through manual question design by human experts. In particular, we intentionally formulated the questions to reduce reliance on explicit bibliographic identifiers, such as author names, publication titles, and publication years. This design provides an independent evaluation setting to assess whether retrieval methods can identify relevant technical evidence without relying heavily on explicit bibliographic cues.

\begin{table*}[]
\centering
\caption{Representative Questions and Answers from the IndustrialQA Benchmark}
\label{tab:industrialqa_examples}
\renewcommand{\arraystretch}{1.25}
\setlength{\tabcolsep}{5pt}
\footnotesize
\resizebox{1.0\textwidth}{!}{%
\begin{tabular}{p{0.05\textwidth} p{0.15\textwidth} p{0.5\textwidth} p{0.3\textwidth}}
\hline\hline
\textbf{Category} & \textbf{Topic} &
\textbf{Example Question} & \textbf{Example Answer} \\
\hline

\multirow{7}{*}{General}
& Task Definition
& What is the main task in the PHME20 data challenge?
& RUL prediction for a filtration system \\

& Sensor Configuration
& What is measurement frequency of pressure sensors in Rock Drill dataset?
& 50 kHz \\

& Dataset Characteristics
& What are the motor speed \& load conditions used in the two operational settings of the ICPHM gearbox dataset?
& 1500 rpm/10 Nm and 2700 rpm/25 Nm (motor speed/load) \\

& Benchmark Settings
& What evaluation metric is adopted for 2021 North America Data Challenge using the N-CMAPSS dataset?
& score = 0.5 $\times$ RMSE + 0.5 $\times$ NASA's scoring function \\

& Common Challenges
& What challenges were associated with the dataset provided in the PHME2021 Data Challenge for manufacturing diagnostics?
& Class imbalance, missing values, multicollinearity, high dimensionality, and noise. \\

\hline

\multirow{12}{*}{Specific}
& Data Processing
& In the study using the Parameterized Fully-Connected Layer (PFL) for RUL prediction, how was sensor data de-noised before being input into the model?
& Hamming filter with a window size of 30 \\

& Feature Engineering
& What statistical features are extracted for Task 1 in the paper using LightGBM and XGBoost for PCB health assessment?
& Mean, standard deviation, variance, count, minimum, maximum, and median. \\

& Model Architecture
& In Xian Yeow Lee (2023), what method is used for fault diagnosis on the ICPHM 2023 planetary gearbox vibration dataset?
& An ensemble of Multi-scale 1D ResNet, LSTM-FCN, and MiniRocket \\

& Model Optimization
& What optimization strategy is used to select the architecture of the stacked deep CNN for RUL estimation?
& Bayesian optimization with repeated random subsampling validation \\

& Performance Results
& What was the final result achieved by Aimiyekagbon et al.'s rule-based diagnostic system in the 2021 PHME Data Challenge?
& Third place in the challenge \\

& Technical Rationale
& Why did Aimiyekagbon et al. choose a rule-based approach for diagnostics on the PHME 2021 electrical fuse quality-control dataset?
& Ease of implementation, interpretation, transparency to both domain experts \& non-experts. \\

\hline\hline
\end{tabular}}
\end{table*}

\subsection{Experimental Setup}

\emph{LLM Backbones:} The performance of HAT-RAG is evaluated using different LLM backbones, including both proprietary models (e.g., GPT-5, GPT-4o, Gemini series) and open-source models (e.g., Qwen, Phi, and Gemma families). This allows evaluation of the framework under different model capacities and configurations. We use GPT-5 as the default model in our agentic workflow to get the main results.

\emph{Baseline RAG Methods:} To evaluate the effectiveness of the proposed HAT-RAG, several baseline methods are considered, including: (1) No RAG, where the LLM directly answers queries without external retrieval; (2) Vanilla RAG, which follows a standard retrieval–generation pipeline; (3) Hybrid RAG, which combines multiple retrieval strategies (adapted from~\cite{omrani2024hybrid}); (4) Hierarchical RAG, which introduces a hierarchical contextual augmentation RAG for document retrieval (adapted from~\cite{chen2024hiqa}); and (5) MS-RAG, a novel LLM-based QA framework which divides RAG into three phases: knowledge extraction, retrieval and evaluation, and response generation~\cite{lee2025agentic}. To make a fair comparison, we add a prompt that instructs LLMs to refuse to answer and output 'uncertain' status when the retrieved chunks do not support LLMs to answer. These baselines represent a wide range of retrieval and reasoning capabilities for comparison with the proposed HAT-RAG framework.

\emph{Evaluation Metrics:} 
Since all benchmark questions are open-ended, a two-stage evaluation procedure combining LLM-based assessment and human verification is adopted. First, GPT-4o is employed as an LLM judge to compare each generated answer with the corresponding question and reference answer. Responses are classified as ``correct'' if they accurately address the question and are consistent with the essential information in the reference answer, without requiring exact wording. Responses containing factual errors or failing to correctly address the question are classified as ``incorrect'', while those explicitly indicating insufficient evidence or information are classified as ``unsure''. The LLM judge first assesses whether a response is correct or incorrect, followed by a second assessment to distinguish incorrect responses from unsure responses among those initially classified as incorrect. Second, all generated answers and their preliminary classifications are manually reviewed by human experts, and any misclassifications are corrected. The final human-verified labels are used to calculate the evaluation metrics.

The main performance is evaluated using accuracy and precision. Let $Q$ denote the total number of questions. The number of QA responses are categorized as correct $N_{\text{corr}}$, incorrect $N_{\text{incorr}}$, or unsure $N_{\text{unsure}}$. Accuracy is defined as the ratio of correctly answered questions over the total number of questions:
\begin{equation}
\text{Accuracy} = \frac{N_{\text{correct}}}{N_{\text{correct}} + N_{\text{incorrect}}+N_{\text{unsure}}}
\end{equation}
Precision is defined as the ratio of correct answers among all non-uncertain responses:
\begin{equation}
\text{Precision} = \frac{N_{\text{correct}}}{N_{\text{correct}} + N_{\text{incorrect}}}
\end{equation}

To analyze the effectiveness of the retrieval filtering process, we further introduce two metrics: compression rate and hit rate. The compression rate measures the average proportion of documents retained after filtering across all queries:
\begin{equation}
\text{Compression Rate} = \frac{1}{Q} \sum_{i=1}^{Q} \frac{|\mathcal{D}_i^{\text{cand}}|}{|\mathcal{D}|}
\end{equation}
where \(\mathcal{D}\) denotes the full document set, and \(\mathcal{D}_i^{\text{cand}}\) is filtered candidate set for query \(q_i\). The hit rate measures the proportion of queries for which the ground-truth document appears in the filtered candidate set:
\begin{equation}
\text{Hit Rate} = \frac{1}{Q} \sum_{i=1}^{Q} \mathbf{1}\left(d_i^{\text{gt}} \in \mathcal{D}_i^{\text{cand}}\right)
\end{equation}
where \(d_i^{\text{gt}}\) denotes the ground-truth document for query \(q_i\). 

To evaluate the ranking performance of the Finder agent, we use three metrics: Top-$k$ rate, average rank, and mean reciprocal rank (MRR). Let $\text{rank}_i$ be the rank position of the ground-truth document for the $i$-th query. The Top-$k$ rate is defined as:
\begin{equation}
\text{Top-}k\ \text{Rate} = \frac{1}{Q} \sum_{i=1}^{Q} \mathbb{I}(\text{rank}_i \leq k),
\end{equation}
where $\mathbb{I}(\cdot)$ is an indicator function that equals 1 if the condition is satisfied and 0 otherwise. The average rank and MRR are defined as:
\begin{equation}
\text{AvgRank} = \frac{1}{Q} \sum_{i=1}^{Q} \text{rank}_i, \quad \text{MRR} = \frac{1}{Q} \sum_{i=1}^{Q} \frac{1}{\text{rank}_i}
\end{equation}

\emph{Hardware and Software Configurations:} All experiments are conducted on a Windows workstation equipped with an Intel Core i9-14900K CPU (24 cores) and an NVIDIA RTX A5000 GPU with 32 GB memory. Documents are converted from PDF to structured markdown format using the Nougat model~\cite{blecher2023nougat}. For embedding generation, the \texttt{text-embedding-3-small} model from OpenAI is used to encode queries and document content. In the Finder agent, fuzzy matching is implemented using the fuzz.partial\_ratio() function from the fuzzywuzzy library, with matching thresholds of 80 for author and 50 for title. The importance weights $w_k$ are set to 0.05 for task, year, industrial system, and domain, and 0.08 for title and author. The top-$K$ documents are set to 5 during ranking, and the final relevance score is computed with weight $\alpha = 0.4$. In the Researcher agent, the top-5 documents are explored sequentially. For each document, the first retrieval selects the top-6 sections with $\lambda = 0.9$, and the second pass expands to the top-8 sections. The maximum context length is limited to 25,000 characters. These configurations ensure a balance between retrieval coverage and computational efficiency.

\begin{table*}[]
    \caption{Comparison of different retrieval-augmented generation methods on the IndustrialQA dataset.}
    \label{tab1}
    \begin{center}
    \resizebox{0.95\textwidth}{!}{
    \renewcommand{\arraystretch}{1.3}
    \begin{tabular}{c|ccccc|ccccc|cc}
    \hline
    \multirow{3}{*}{Method}               & \multicolumn{5}{c|}{Specific} & \multicolumn{5}{c|}{General} & \multicolumn{2}{c}{Overall} \\ \cline{2-13} 
     &
      \multicolumn{3}{c|}{Response} &
      \multicolumn{2}{c|}{Score} &
      \multicolumn{3}{c|}{Response} &
      \multicolumn{2}{c|}{Score} &
      \multicolumn{2}{c}{Score} \\ \cline{2-13} 
     &
      Correct &
      Incorrect &
      \multicolumn{1}{c|}{Unsure} &
      Accuracy &
      Precision &
      Correct &
      Incorrect &
      \multicolumn{1}{c|}{Unsure} &
      Accuracy &
      Precision &
      \multicolumn{1}{l}{Accuracy} &
      \multicolumn{1}{l}{Precision} \\ \hline
    No RAG                                & 59   & 58   & 285  & 14.68  & 50.43  & 28   & 23  & 97  & 18.92  & 54.90  & 15.82        & 51.79        \\
    Vanilla RAG                           & 167   & 85   & 150  & 41.54  & 66.27 & 84  & 23  & 41  & 56.76  & 78.50 & 45.64        & 69.92        \\
    Hybrid RAG~\cite{omrani2024hybrid}                              & 159   & 79  & 164  & 39.55  & 66.80   & 95   & 15  & 38  & 64.19  & 86.36   & 46.18        & 72.99        \\
    \multicolumn{1}{l|}{Hierarchical RAG~\cite{chen2024hiqa}} & 207   & 88   & 107  & 51.49  & 70.17  & 102   & 21  & 25  & 68.92  & 82.93  & 56.18        & 73.92        \\
    MS-RAG~\cite{lee2025agentic}                                 & 313   & 49   & 40  & 77.86  & 86.46 & 114  & 28  & 6  & 77.03  & 80.28 & 77.64        & 84.72        \\
    HAT-RAG                              & 390   & 8   & 4  & \textbf{97.01}  & \textbf{97.99}  & 138   & 8  & 2  & \textbf{93.24}  & \textbf{94.52}  & \textbf{96.00}        & \textbf{97.06}        \\ \hline
    \end{tabular}}
    \end{center}
\end{table*}

\section{Results and Analysis}
\label{Results and Analysis}

In this section, we evaluate HAT-RAG's performance on IndustrialQA from multiple perspectives, including baseline comparisons, evaluations across different LLM backbones, and an ablation study. We further evaluate HAT-RAG on BioPrintQA, an independently constructed benchmark focused on a specialized manufacturing domain. We also examine computational efficiency and present representative case studies, followed by a discussion of limitations and future work.

\subsection{Baseline Comparison}

Table~\ref{tab1} presents the performance comparison between the proposed HAT-RAG and several baseline methods on the IndustrialQA benchmark. To ensure a fair comparison, all methods use the same LLM backbone (GPT-5). HAT-RAG consistently outperforms all baselines across both specific and general QA tasks, achieving an overall accuracy of 96.00\% and precision of 97.06\%. Compared with standard RAG, the proposed method significantly increases the number of correct responses while reducing incorrect and unsure outputs, indicating improved answer reliability. Compared with more advanced methods such as Hybrid RAG~\cite{omrani2024hybrid} and Hierarchical RAG~\cite{chen2024hiqa}, which improve retrieval through hybrid strategies or hierarchical contextual augmentation, HAT-RAG still shows clear performance gains. These methods mainly focus on improving retrieval quality but do not explicitly verify whether the retrieved information is sufficient to support the final answer. MS-RAG~\cite{lee2025agentic} introduces an additional chunk-level relevance assessment and achieves improved performance (77.64\% accuracy), but it still lacks a mechanism to verify answer completeness and consistency during generation. In contrast, HAT-RAG introduces a structured multi-agent workflow that jointly considers retrieval, reasoning, and verification. This leads to a further improvement of 18.36\% in accuracy and 12.34\% in precision compared with the second-best approach. 

\subsection{Comparison Across LLM Backbones}

To investigate the impact of LLM capability on the proposed framework, we evaluate HAT-RAG using different LLM backbones, including both private and open-source models. For each backbone, all LLM-based components, including the Extractor, Parser, and Researcher agents, are consistently replaced with the corresponding model, and the metadata database is reconstructed accordingly. As shown in Table~\ref{tab2}, the performance of HAT-RAG is influenced by the model capability. Models with stronger reasoning and instruction-following ability lead to consistently better performance. GPT-5 achieves the best results with 96.00\% overall accuracy and 97.06\% precision, followed by Gemini 2.5 Flash with 91.09\% accuracy. In contrast, smaller or less capable models such as Gemini 2.0 Flash, GPT-4o, and open-source models (e.g., Qwen3-8B, Gemma3-12B) show noticeable performance degradation, particularly in specific QA tasks that require detailed technical reasoning and evidence synthesis. This trend indicates that the effectiveness of HAT-RAG depends not only on retrieval quality but also on the model's ability to interpret retrieved content, verify evidence, and perform iterative reasoning. Since HAT-RAG involves multiple LLM-based stages, including metadata extraction, query interpretation, evidence assessment, and self-reflection, weaker LLMs may struggle to perform these tasks effectively, potentially leading to increased incorrect or incomplete responses. These results suggest that the choice of LLM backbone is an important factor in achieving reliable industrial QA performance with HAT-RAG.

\begin{table}[]
\caption{Experimental results of different LLM models used for the proposed HAT-RAG framework.}
\label{tab2}
\begin{center}
\resizebox{1.0\linewidth}{!}{
\renewcommand{\arraystretch}{1.5}
\begin{tabular}{ccccccc}
\hline
\multicolumn{1}{c|}{\multirow{2}{*}{Model}} &
  \multicolumn{2}{c|}{Specific} &
  \multicolumn{2}{c|}{General} &
  \multicolumn{2}{c}{Overall} \\ \cline{2-7} 
\multicolumn{1}{c|}{} &
  \multicolumn{1}{c|}{Accuracy} &
  \multicolumn{1}{c|}{Precision} &
  \multicolumn{1}{c|}{Accuracy} &
  \multicolumn{1}{c|}{Precision} &
  \multicolumn{1}{c|}{Accuracy} &
  Precision \\ \hline
                                      & \multicolumn{6}{c}{Private model}                                     \\ \hline
\multicolumn{1}{c|}{GPT-5}            & 97.01\% & \multicolumn{1}{c|}{97.99\%} & 93.24\% & \multicolumn{1}{c|}{94.52\%} & 96.00\% & 97.06\% \\
\multicolumn{1}{c|}{GPT-4o}           & 73.13\% & \multicolumn{1}{c|}{81.44\%} & 82.43\% & \multicolumn{1}{c|}{93.13\%} & 75.63\% & 83.20\% \\
\multicolumn{1}{c|}{Gemini 2.5 Flash} & 91.20\% & \multicolumn{1}{c|}{93.62\%} & 90.54\% & \multicolumn{1}{c|}{95.04\%} & 91.09\% & 94.00\% \\
\multicolumn{1}{c|}{Gemini 2.0 Flash} & 82.09\% & \multicolumn{1}{c|}{85.71\%} & 80.41\% & \multicolumn{1}{c|}{86.86\%} & 81.64\% & 86.02\% \\ \hline
                                      & \multicolumn{6}{c}{Open-source model}                                 \\ \hline
\multicolumn{1}{c|}{Phi4 (14B)}     & 79.35\% & \multicolumn{1}{c|}{83.95\%} & 86.49\% & \multicolumn{1}{c|}{88.89\%} & 81.27\% & 85.30\% \\
\multicolumn{1}{c|}{Qwen3-8B}         & 77.36\% & \multicolumn{1}{c|}{81.62\%} & 73.65\% & \multicolumn{1}{c|}{80.74\%} & 76.36\% & 81.40\% \\
\multicolumn{1}{c|}{Qwen3-14B}         & 80.60\% & \multicolumn{1}{c|}{83.50\%} & 86.49\% & \multicolumn{1}{c|}{88.28\%}& 82.18\% & 84.80\% \\
\multicolumn{1}{c|}{Gemma3-12B}       & 73.63\% & \multicolumn{1}{c|}{77.69\%} & 81.08\% & \multicolumn{1}{c|}{87.60\%} & 75.63\% & 80.31\% \\ \hline
\end{tabular}}
\end{center}
\end{table}

\subsection{Ablation Study}

To better understand the contribution of each component in HAT-RAG, we conduct multiple ablation studies on different agents and key design choices. We first analyze the impact of key components in the Researcher agent, as shown in Table~\ref{tab3}. Removing the self-check mechanism leads to a significant drop in performance, especially for general QA (accuracy decreases from 93.24\% to 80.41\%), indicating that answer verification is critical for ensuring consistency with retrieved evidence. Disabling the memory module also degrades performance. This shows the importance of cross-document evidence accumulation for handling complex queries. In addition, accuracy and precision also drop when removing the second-pass retrieval or question refinement. This indicates that iterative reasoning and refinement contribute to improved answer completeness. Overall, each component plays a complementary role, and their combination is necessary to achieve reliable performance.

\begin{table}[]
\caption{Ablation study for Researcher Agent.}
\label{tab3}
\begin{center}
\resizebox{1.0\linewidth}{!}{
\begin{tabular}{lcccc}
\toprule
\multirow{2}{*}{Ablation} & \multicolumn{2}{c}{Specific} & \multicolumn{2}{c}{General} \\ \cmidrule(lr){2-3} \cmidrule(lr){4-5}
                           & Accuracy & Precision & Accuracy & Precision \\ \midrule
Proposed                       & 97.01 & 97.99 & 93.24 & 94.52 \\ \midrule
w/o Self Check    & 90.55 & 96.04 & 80.41 & 93.70 \\
w/o Memory        & 94.78 & 96.45 & 91.22 & 94.40 \\
w/o Second Pass   & 91.04 & 94.08 & 91.89 & 93.79 \\
w/o Question Refine            & 94.53 & 95.72 & 91.22 & 93.75 \\ \bottomrule
\end{tabular}
}
\end{center}
\end{table}

We then evaluate the effect of parsed condition fields used in the Parser and Finder agents, as illustrated in Table~\ref{tab4}. Using more structured metadata fields (e.g., task, domain, system, title, and author) significantly improves filtering efficiency, leading to a low compression rate while maintaining a high hit rate. As fewer fields are used, the candidate set becomes larger (compression rate increases), although the hit rate remains high. This indicates that metadata-guided filtering effectively reduces the search space without losing relevant documents. When no condition fields are used, the system degenerates to full retrieval over the corpus, resulting in maximum compression (100\%) but no filtering benefit. 

\begin{table}[]
\caption{Ablation study for Parsed Condition Fields.}
\label{tab4}
\begin{center}
\resizebox{1.0\linewidth}{!}{
\begin{tabular}{cccccc cc}
\toprule
\multicolumn{6}{c}{Fields} & \multicolumn{2}{c}{Metrics (\%)} \\
\cmidrule(lr){1-6} \cmidrule(lr){7-8}
Task & Year & Domain & System & Title & Author & Hit $\uparrow$ & Compression $\downarrow$ \\ \midrule
\checkmark & \checkmark & \checkmark & \checkmark & \checkmark & \checkmark & 97.76 & 11.09 \\ 
\checkmark & \checkmark & \checkmark & \checkmark & \checkmark & $\times$ & 97.76 & 23.05 \\ 
\checkmark & \checkmark & \checkmark & \checkmark & $\times$  & $\times$  & 98.01   & 23.55   \\
\checkmark & \checkmark & \checkmark & $\times$ & $\times$  & $\times$  & 98.26   & 32.68   \\
\checkmark & \checkmark & $\times$ & $\times$ & $\times$  & $\times$  & 99.00   & 39.03   \\
\checkmark & $\times$ & $\times$ & $\times$ & $\times$  & $\times$  & 99.00   & 74.67   \\
$\times$   & $\times$   & $\times$   & $\times$   & $\times$  & $\times$  & 100  & 100  \\ \bottomrule
\end{tabular}
}
\end{center}
\end{table}

Finally, we analyze the effect of the auxiliary matching weight $\alpha$ in the Finder ranking process, as shown in Table~\ref{tab5}. Here, the semantic similarity weight is fixed, and $\alpha$ controls the contribution of lexical overlap and metadata-based matching. When $\alpha=0$ (ablation study), the model relies only on semantic similarity and shows a relatively lower ranking performance. Introducing a moderate auxiliary weight improves Top-5 rate and MRR, with the best performance observed around $\alpha=0.4$. Larger values of $\alpha$ slightly degrade performance, indicating that overemphasizing auxiliary signals may introduce noise. These results suggest that combining semantic and auxiliary matching with a balanced weight is important for effective document ranking.

\begin{table}[]
\caption{Impact of auxiliary matching weight $\alpha$ in Finder retrieval.}
\label{tab5}
\begin{center}
\resizebox{1.0\linewidth}{!}{
\begin{tabular}{cccc}
\toprule
Weight $\alpha$ & Top-5 Rate (\%) $\uparrow$ & Avg. Rank $\downarrow$ & MRR $\uparrow$ \\ \midrule
0.0 (Ablated) & 95.77 & 1.304 & 0.9285 \\
0.4 & 96.02 & \textbf{1.243} & \textbf{0.9464} \\
0.8 & \textbf{96.27} & 1.284 & 0.9415 \\
1.2 & 96.02 & 1.325 & 0.9345 \\
1.6 & 95.52 & 1.363 & 0.9323 \\ \bottomrule
\end{tabular}
}
\end{center}
\end{table}

\subsection{Evaluation on BioPrintQA}

To evaluate HAT-RAG on BioPrintQA, we adapt the same experimental configurations and evaluation procedures as those used for IndustrialQA. Table~\ref{tab:bioprintqa} presents the results using GPT-5 as the LLM backbone. Among the baseline methods, MS-RAG achieves the highest accuracy of 72.45\%, followed by Hierarchical RAG (64.61\%), Hybrid RAG (58.67\%), and Vanilla RAG (50.12\%), while No RAG achieves only 23.04\%. HAT-RAG outperforms all baselines, achieving an accuracy of 87.65\% and a precision of 92.25\%. Compared with MS-RAG, HAT-RAG improves accuracy from 72.45\% to 87.65\% and precision from 83.11\% to 92.25\%, with 64 additional correctly answered questions. It also reduces both incorrect responses (62 to 31) and uncertain responses (54 to 21), suggesting that HAT-RAG can more effectively locate relevant technical information and provide evidence-supported answers. In addition, only 6.89\% (29/421) of BioPrintQA questions contain explicit bibliographic identifiers, compared with 37.64\% (207/550) in IndustrialQA. Despite the substantially lower prevalence of such identifiers, HAT-RAG maintains a clear performance advantage over the baseline methods, suggesting that its effectiveness is not limited to questions containing explicit bibliographic cues. These results further demonstrate the effectiveness of HAT-RAG beyond the original IndustrialQA benchmark, supporting its applicability to a larger corpus in a specialized manufacturing domain.

\begin{table}[]
    \caption{Comparison of different retrieval-augmented generation methods on the BioPrintQA dataset.}
    \label{tab:bioprintqa}
    \begin{center}
    \resizebox{1.0\linewidth}{!}{
    \renewcommand{\arraystretch}{1.3}
    \begin{tabular}{c|ccc|cc}
    \hline
    \multirow{2}{*}{Method}
    & \multicolumn{3}{c|}{Response}
    & \multicolumn{2}{c}{Score (\%)} \\ \cline{2-6}
    & Correct & Incorrect & Unsure
    & Accuracy & Precision \\ \hline
    No RAG & 97 & 105 & 219 & 23.04 & 48.02 \\
    Vanilla RAG & 211 & 94 & 116 & 50.12 & 69.18 \\
    Hybrid RAG~\cite{omrani2024hybrid}
        & 247 & 70 & 104 & 58.67 & 77.92 \\
    Hierarchical RAG~\cite{chen2024hiqa}
        & 272 & 77 & 72 & 64.61 & 77.94 \\
    MS-RAG~\cite{lee2025agentic}
        & 305 & 62 & 54 & 72.45 & 83.11 \\
    HAT-RAG
        & 369 & 31 & 21
        & \textbf{87.65} & \textbf{92.25} \\ \hline
    \end{tabular}}
    \end{center}
\end{table}

\subsection{Computational Cost Analysis}

Table~\ref{tab:runtime_industrialQA} and Table~\ref{tab:runtime_bioprintQA} compare computational costs of different methods on IndustrialQA and BioPrintQA, respectively, using GPT-5 as the LLM backbone. The evaluation considers average online runtime per question, average LLM calls per question, and one-time offline preprocessing time. Conventional RAG methods exhibit relatively low online latency, ranging from 8.49 to 9.85 seconds on IndustrialQA and 11.08 to 16.88 seconds on BioPrintQA, with a single LLM call per question. In contrast, MS-RAG and HAT-RAG require multiple LLM calls and substantially longer execution times, reflecting the computational overhead introduced by their more complex retrieval and answer generation processes. HAT-RAG requires 49.25 seconds and 4.40 LLM calls per question on IndustrialQA, compared with 100.94 seconds and 7.23 calls on BioPrintQA. Its online runtime is lower than that of MS-RAG on IndustrialQA but slightly higher on BioPrintQA, while their offline preprocessing times remain comparable on both benchmarks. Although HAT-RAG introduces additional computational overhead compared with conventional RAG methods, its higher accuracy and precision demonstrate the benefits of its metadata-guided hierarchical retrieval and multi-agent reasoning framework. These results highlight the trade-off between computational cost and answer quality, which should be considered when applying HAT-RAG to industrial knowledge-intensive QA tasks with different latency requirements.

\begin{table}[]
\caption{Computational efficiency comparison of different
methods on the IndustrialQA benchmark.}
\label{tab:runtime_industrialQA}
\centering
\small
\setlength{\tabcolsep}{1pt}
\renewcommand{\arraystretch}{1.15}
\begin{tabular}{lccc}
\hline
Method &
\begin{tabular}[c]{@{}c@{}}
Online Runtime\\(avg.s/question)
\end{tabular} &
\begin{tabular}[c]{@{}c@{}}
Avg. LLM\\Calls/Question
\end{tabular} &
\begin{tabular}[c]{@{}c@{}}
Offline Cost\\ (one-time,s)
\end{tabular} \\
\hline
No RAG          & 8.49 & 1.00 & -- \\
Vanilla RAG    & 9.85 & 1.00 & 3019.69 \\
HybridRAG       & 9.72 & 1.00 & 3072.25 \\
Hierarchical RAG & 9.18 & 1.00 & 3258.31 \\
MS-RAG           & 78.10 & 5.76 & 3376.69 \\
HAT-RAG         & 49.25 & 4.40 & 3414.75 \\
\hline
\multicolumn{4}{@{}l@{}}{%
\parbox{\linewidth}{\footnotesize
Online runtime and LLM calls are averaged per question.
Offline costs are incurred once per corpus and include PDF-to-markdown conversion.}} \\
\end{tabular}
\end{table}

\begin{table}[]
\caption{Computational efficiency comparison of different
methods on the BioPrintQA benchmark.}
\label{tab:runtime_bioprintQA}
\centering
\setlength{\tabcolsep}{1pt}
\renewcommand{\arraystretch}{1.15}
\renewcommand{\arraystretch}{1.0}
\begin{tabular}{lccc}
\hline
Method &
\begin{tabular}[c]{@{}c@{}}
Online Runtime\\(avg.s/question)
\end{tabular} &
\begin{tabular}[c]{@{}c@{}}
Avg. LLM\\Calls/Question
\end{tabular} &
\begin{tabular}[c]{@{}c@{}}
Offline Cost\\ (one-time,s)
\end{tabular} \\
\hline
No RAG          & 11.08 & 1.00 & -- \\
Vanilla RAG    & 13.76 & 1.00 & 25935.24 \\
HybridRAG       & 16.88 & 1.00 & 26189.34 \\
Hierarchical RAG & 15.71 & 1.00 & 26616.73 \\
MS-RAG           & 93.45 & 6.08 & 27475.45 \\
HAT-RAG         & 100.94 & 7.23 & 27863.81 \\
\hline
\multicolumn{4}{@{}l@{}}{%
\parbox{\linewidth}{\footnotesize
Online runtime and LLM calls are averaged per question.
Offline costs are incurred once per corpus and include PDF-to-markdown conversion.}} \\
\end{tabular}
\end{table}

\subsection{Case Study}

\begin{figure*}[]
\centering
\includegraphics[width=1.0\linewidth]{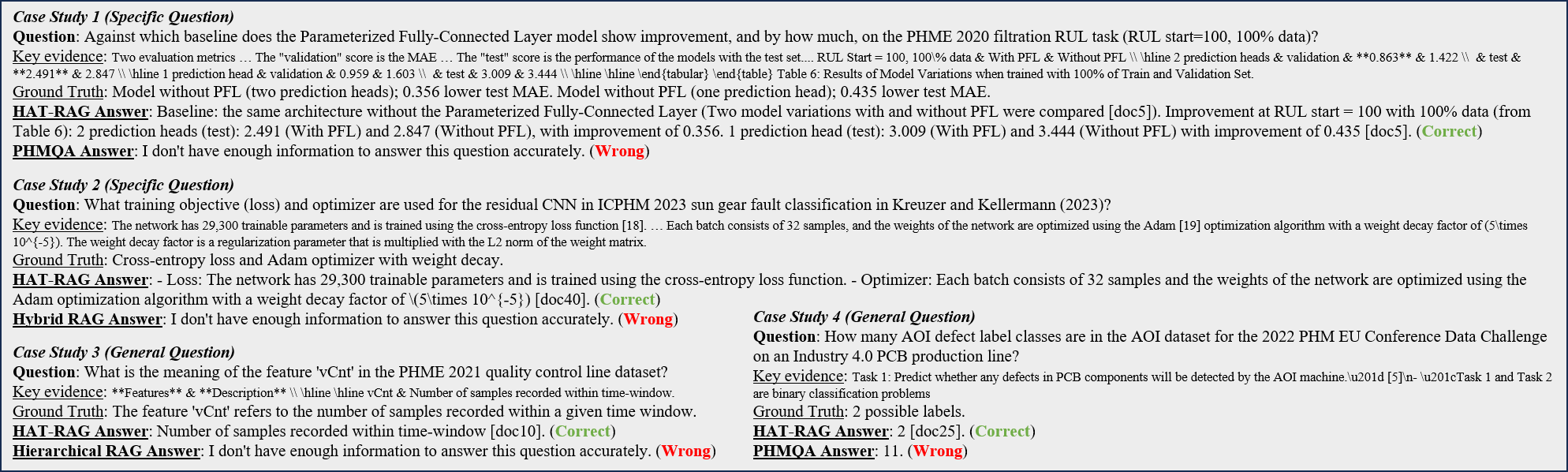}
\caption{Representative case studies on the IndustrialQA dataset comparing HAT-RAG with other RAG-based methods.}
\label{TIR_Fig5}
\end{figure*}

To further illustrate the effectiveness of the proposed HAT-RAG, representative case studies including both general and specific questions from the IndustrialQA dataset are presented in Fig.~\ref{TIR_Fig5}. Compared with baseline RAG-based methods, which often fail to locate sufficient evidence and produce incomplete or unsupported responses, HAT-RAG retrieves consistent evidence and produces a verified answer. For instance, in case study 1, HAT-RAG correctly identifies the baseline model and quantifies the improvement by extracting numerical evidence from the retrieved document, while the baseline method fails to provide an answer due to insufficient evidence. Similar behavior is also observed across other examples. These examples demonstrate that HAT-RAG can effectively locate relevant information and generate evidence-based answers, thereby improving reliability in industrial QA.

\begin{figure*}[]
\centering
\includegraphics[width=1.0\linewidth]{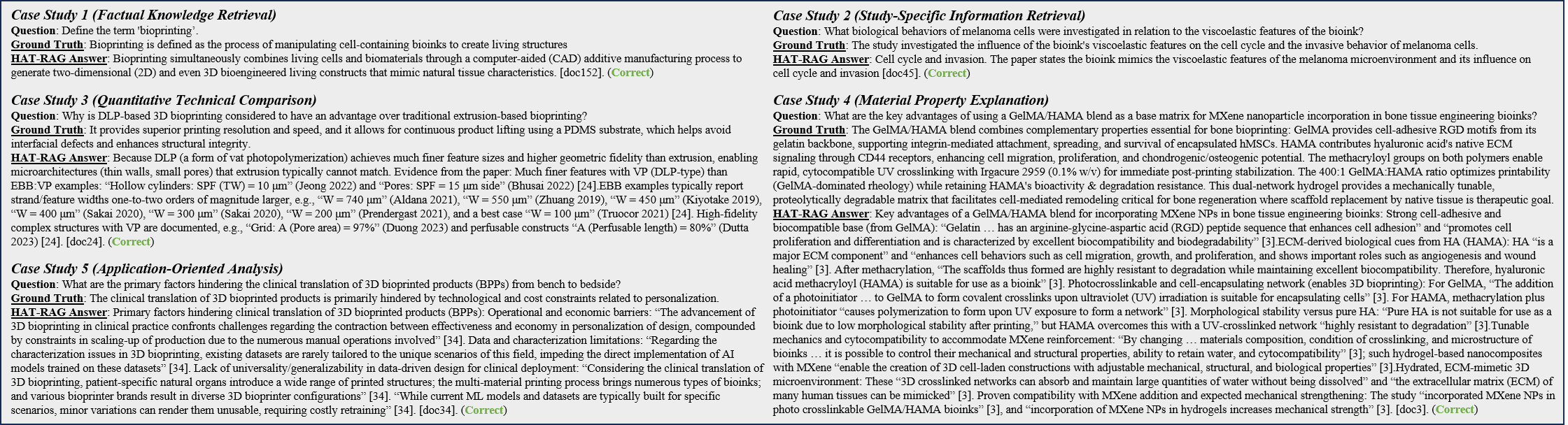}
\caption{Representative examples from the BioPrintQA benchmark with HAT-RAG responses.}
\label{TIR_Fig6}
\end{figure*}

Furthermore, Fig.~\ref{TIR_Fig6} presents five representative examples from BioPrintQA, illustrating HAT-RAG's ability to address diverse technical questions in bioprinting domain.  The examples range from straightforward factual questions to more detailed explanations of material properties, manufacturing processes, and practical challenges. For instance, HAT-RAG supports its comparison of DLP-based and extrusion-based bioprinting with quantitative evidence, provides detailed explanations of the complementary properties of GelMA/HAMA-based bioinks, and offers a comprehensive discussion of the technical, economic, and data-related challenges associated with clinical translation. These examples complement the quantitative results in Section V-D by showing how HAT-RAG retrieves and presents technical information at different levels of detail.

\subsection{Discussion: Limitations and Future Directions}
Despite the strong performance of HAT-RAG, several limitations should be noted. First, the framework relies on multiple LLM calls across different agents, which introduces non-negligible computational cost and latency, as quantified in Section V-E, especially in the iterative reasoning process of the Researcher agent. Second, the overall performance is still influenced by the capability of the LLM backbone, as weaker models may not fully utilize retrieved evidence for reasoning and verification. Third, the current framework assumes a well-structured metadata-enhanced corpus constructed by the Extractor agent; its effectiveness may decrease when document quality is low, which may in turn affect metadata extraction. Future work will focus on improving system efficiency through lightweight agent design and caching strategies, enhancing robustness under noisy or incomplete data conditions, and further validation across larger document collections and more diverse real-world industrial domains to assess scalability and generalizability.

\section{Conclusion}
\label{Conclusion}
This paper presents HAT-RAG, an LLM-empowered hierarchical agentic retrieval-augmented generation framework for industrial question answering. By coordinating multiple specialized LLM agents, the proposed framework supports structured corpus construction, query understanding, hierarchical retrieval, and evidence-based reasoning within a unified workflow. In particular, the Researcher agent introduces an iterative reasoning and verification process with memory support, enabling more reliable answer generation compared with conventional RAG pipelines. To support systematic evaluation, an LLM-driven QA benchmark generation pipeline is developed, allowing scalable construction of industrial QA datasets with human-in-the-loop refinement. Experimental results on the IndustrialQA benchmark demonstrate that HAT-RAG achieves strong performance across both general and specific QA tasks, with clear improvements over existing RAG-based baselines in terms of accuracy and precision. Further evaluation on BioPrintQA demonstrates the effectiveness of HAT-RAG on a larger, domain-specific document corpus. Overall, this work highlights the potential of agentic RAG frameworks as a foundational paradigm for next-generation industrial knowledge systems, toward more trustworthy, scalable, and evidence-driven decision support in real-world engineering applications.


\printcredits

\bibliographystyle{cas-model2-names}

\bibliography{cas-refs}

\begin{thebibliography}{47}
\expandafter\ifx\csname natexlab\endcsname\relax\def\natexlab#1{#1}\fi
\providecommand{\url}[1]{\texttt{#1}}
\providecommand{\href}[2]{#2}
\providecommand{\path}[1]{#1}
\providecommand{\DOIprefix}{doi:}
\providecommand{\ArXivprefix}{arXiv:}
\providecommand{\URLprefix}{URL: }
\providecommand{\Pubmedprefix}{pmid:}
\providecommand{\doi}[1]{\href{http://dx.doi.org/#1}{\path{#1}}}
\providecommand{\Pubmed}[1]{\href{pmid:#1}{\path{#1}}}
\providecommand{\bibinfo}[2]{#2}
\ifx\xfnm\relax \def\xfnm[#1]{\unskip,\space#1}\fi
\bibitem[{Manesh et~al.(2020)Manesh, Pellegrini, Marzi and Dabic}]{manesh2020knowledge}
\bibinfo{author}{Manesh, M.F.}, \bibinfo{author}{Pellegrini, M.M.}, \bibinfo{author}{Marzi, G.}, \bibinfo{author}{Dabic, M.}, \bibinfo{year}{2020}.
\newblock \bibinfo{title}{Knowledge management in the fourth industrial revolution: Mapping the literature and scoping future avenues}.
\newblock \bibinfo{journal}{IEEE Transactions on Engineering Management} \bibinfo{volume}{68}, \bibinfo{pages}{289--300}.
\bibitem[{Lu et~al.(2018)Lu, Jin, Zhang, Qiu and Wu}]{lu2018study}
\bibinfo{author}{Lu, R.}, \bibinfo{author}{Jin, X.}, \bibinfo{author}{Zhang, S.}, \bibinfo{author}{Qiu, M.}, \bibinfo{author}{Wu, X.}, \bibinfo{year}{2018}.
\newblock \bibinfo{title}{A study on big knowledge and its engineering issues}.
\newblock \bibinfo{journal}{IEEE Transactions on Knowledge and Data Engineering} \bibinfo{volume}{31}, \bibinfo{pages}{1630--1644}.
\bibitem[{Kang et~al.(2026)Kang, Zhu, Green and Brilakis}]{kang2026knowledge}
\bibinfo{author}{Kang, R.}, \bibinfo{author}{Zhu, J.}, \bibinfo{author}{Green, S.}, \bibinfo{author}{Brilakis, I.}, \bibinfo{year}{2026}.
\newblock \bibinfo{title}{Knowledge graphs for operational decision-making in industrial maintenance: A systematic review}.
\newblock \bibinfo{journal}{Expert Systems With Applications} \bibinfo{volume}{299}, \bibinfo{pages}{130172}.
\bibitem[{Schlemitz and Mezhuyev(2024)}]{schlemitz2024approaches}
\bibinfo{author}{Schlemitz, A.}, \bibinfo{author}{Mezhuyev, V.}, \bibinfo{year}{2024}.
\newblock \bibinfo{title}{Approaches for data collection and process standardization in smart manufacturing: Systematic literature review}.
\newblock \bibinfo{journal}{Journal of Industrial Information Integration} \bibinfo{volume}{38}, \bibinfo{pages}{100578}.
\bibitem[{Hambarde and Proenca(2023)}]{hambarde2023information}
\bibinfo{author}{Hambarde, K.A.}, \bibinfo{author}{Proenca, H.}, \bibinfo{year}{2023}.
\newblock \bibinfo{title}{Information retrieval: recent advances and beyond}.
\newblock \bibinfo{journal}{IEEE Access} \bibinfo{volume}{11}, \bibinfo{pages}{76581--76604}.
\bibitem[{Lee and Su(2025)}]{lee2025rethinking}
\bibinfo{author}{Lee, J.}, \bibinfo{author}{Su, H.}, \bibinfo{year}{2025}.
\newblock \bibinfo{title}{Rethinking industrial artificial intelligence: A unified foundation framework}.
\newblock \bibinfo{journal}{International Journal of AI for Materials and Design} \bibinfo{volume}{2}, \bibinfo{pages}{56--68}.
\bibitem[{Ren et~al.(2025)Ren, Wang, Dong, Jia, Li, Wang, Laili, Huang, Zhang and Li}]{ren2025industrial}
\bibinfo{author}{Ren, L.}, \bibinfo{author}{Wang, H.}, \bibinfo{author}{Dong, J.}, \bibinfo{author}{Jia, Z.}, \bibinfo{author}{Li, S.}, \bibinfo{author}{Wang, Y.}, \bibinfo{author}{Laili, Y.}, \bibinfo{author}{Huang, D.}, \bibinfo{author}{Zhang, L.}, \bibinfo{author}{Li, B.}, \bibinfo{year}{2025}.
\newblock \bibinfo{title}{Industrial foundation model}.
\newblock \bibinfo{journal}{IEEE Transactions on Cybernetics} .
\bibitem[{Hu et~al.(2023)Hu, Liu, Zhao, Hou, Nie and Li}]{hu2023survey}
\bibinfo{author}{Hu, L.}, \bibinfo{author}{Liu, Z.}, \bibinfo{author}{Zhao, Z.}, \bibinfo{author}{Hou, L.}, \bibinfo{author}{Nie, L.}, \bibinfo{author}{Li, J.}, \bibinfo{year}{2023}.
\newblock \bibinfo{title}{A survey of knowledge enhanced pre-trained language models}.
\newblock \bibinfo{journal}{IEEE Transactions on Knowledge and Data Engineering} \bibinfo{volume}{36}, \bibinfo{pages}{1413--1430}.
\bibitem[{Naveed et~al.(2025)Naveed, Khan, Qiu, Saqib, Anwar, Usman, Akhtar, Barnes and Mian}]{naveed2025comprehensive}
\bibinfo{author}{Naveed, H.}, \bibinfo{author}{Khan, A.U.}, \bibinfo{author}{Qiu, S.}, \bibinfo{author}{Saqib, M.}, \bibinfo{author}{Anwar, S.}, \bibinfo{author}{Usman, M.}, \bibinfo{author}{Akhtar, N.}, \bibinfo{author}{Barnes, N.}, \bibinfo{author}{Mian, A.}, \bibinfo{year}{2025}.
\newblock \bibinfo{title}{A comprehensive overview of large language models}.
\newblock \bibinfo{journal}{ACM Transactions on Intelligent Systems and Technology} \bibinfo{volume}{16}, \bibinfo{pages}{1--72}.
\bibitem[{Singhal et~al.(2025)Singhal, Tu, Gottweis, Sayres, Wulczyn, Amin, Hou, Clark, Pfohl, Cole-Lewis et~al.}]{singhal2025toward}
\bibinfo{author}{Singhal, K.}, \bibinfo{author}{Tu, T.}, \bibinfo{author}{Gottweis, J.}, \bibinfo{author}{Sayres, R.}, \bibinfo{author}{Wulczyn, E.}, \bibinfo{author}{Amin, M.}, \bibinfo{author}{Hou, L.}, \bibinfo{author}{Clark, K.}, \bibinfo{author}{Pfohl, S.R.}, \bibinfo{author}{Cole-Lewis, H.}, et~al., \bibinfo{year}{2025}.
\newblock \bibinfo{title}{Toward expert-level medical question answering with large language models}.
\newblock \bibinfo{journal}{Nature Medicine} \bibinfo{volume}{31}, \bibinfo{pages}{943--950}.
\bibitem[{Wang et~al.(2024)Wang, Wang, Manzoor, Liu, Georgiev, Das and Nakov}]{wang2024factuality}
\bibinfo{author}{Wang, Y.}, \bibinfo{author}{Wang, M.}, \bibinfo{author}{Manzoor, M.A.}, \bibinfo{author}{Liu, F.}, \bibinfo{author}{Georgiev, G.N.}, \bibinfo{author}{Das, R.J.}, \bibinfo{author}{Nakov, P.}, \bibinfo{year}{2024}.
\newblock \bibinfo{title}{Factuality of large language models: A survey}, in: \bibinfo{booktitle}{Proceedings of the 2024 Conference on Empirical Methods in Natural Language Processing}, pp. \bibinfo{pages}{19519--19529}.
\bibitem[{Huang et~al.(2025)Huang, Yu, Ma, Zhong, Feng, Wang, Chen, Peng, Feng, Qin et~al.}]{huang2025survey}
\bibinfo{author}{Huang, L.}, \bibinfo{author}{Yu, W.}, \bibinfo{author}{Ma, W.}, \bibinfo{author}{Zhong, W.}, \bibinfo{author}{Feng, Z.}, \bibinfo{author}{Wang, H.}, \bibinfo{author}{Chen, Q.}, \bibinfo{author}{Peng, W.}, \bibinfo{author}{Feng, X.}, \bibinfo{author}{Qin, B.}, et~al., \bibinfo{year}{2025}.
\newblock \bibinfo{title}{A survey on hallucination in large language models: Principles, taxonomy, challenges, and open questions}.
\newblock \bibinfo{journal}{ACM Transactions on Information Systems} \bibinfo{volume}{43}, \bibinfo{pages}{1--55}.
\bibitem[{Gao et~al.(2023)Gao, Xiong, Gao, Jia, Pan, Bi, Dai, Sun, Wang and Wang}]{gao2023retrieval}
\bibinfo{author}{Gao, Y.}, \bibinfo{author}{Xiong, Y.}, \bibinfo{author}{Gao, X.}, \bibinfo{author}{Jia, K.}, \bibinfo{author}{Pan, J.}, \bibinfo{author}{Bi, Y.}, \bibinfo{author}{Dai, Y.}, \bibinfo{author}{Sun, J.}, \bibinfo{author}{Wang, H.}, \bibinfo{author}{Wang, H.}, \bibinfo{year}{2023}.
\newblock \bibinfo{title}{Retrieval-augmented generation for large language models: A survey}.
\newblock \bibinfo{journal}{arXiv preprint arXiv:2312.10997} \bibinfo{volume}{2}.
\bibitem[{Fan et~al.(2024)Fan, Ding, Ning, Wang, Li, Yin, Chua and Li}]{fan2024survey}
\bibinfo{author}{Fan, W.}, \bibinfo{author}{Ding, Y.}, \bibinfo{author}{Ning, L.}, \bibinfo{author}{Wang, S.}, \bibinfo{author}{Li, H.}, \bibinfo{author}{Yin, D.}, \bibinfo{author}{Chua, T.S.}, \bibinfo{author}{Li, Q.}, \bibinfo{year}{2024}.
\newblock \bibinfo{title}{A survey on rag meeting llms: Towards retrieval-augmented large language models}, in: \bibinfo{booktitle}{Proceedings of the 30th ACM SIGKDD conference on knowledge discovery and data mining}, pp. \bibinfo{pages}{6491--6501}.
\bibitem[{Arslan et~al.(2024)Arslan, Ghanem, Munawar and Cruz}]{arslan2024survey}
\bibinfo{author}{Arslan, M.}, \bibinfo{author}{Ghanem, H.}, \bibinfo{author}{Munawar, S.}, \bibinfo{author}{Cruz, C.}, \bibinfo{year}{2024}.
\newblock \bibinfo{title}{A survey on rag with llms}.
\newblock \bibinfo{journal}{Procedia computer science} \bibinfo{volume}{246}, \bibinfo{pages}{3781--3790}.
\bibitem[{Ling et~al.(2025)Ling, Zhao, Lu, Deng, Zheng, Wang, Chowdhury, Li, Cui, Zhang et~al.}]{ling2025domain}
\bibinfo{author}{Ling, C.}, \bibinfo{author}{Zhao, X.}, \bibinfo{author}{Lu, J.}, \bibinfo{author}{Deng, C.}, \bibinfo{author}{Zheng, C.}, \bibinfo{author}{Wang, J.}, \bibinfo{author}{Chowdhury, T.}, \bibinfo{author}{Li, Y.}, \bibinfo{author}{Cui, H.}, \bibinfo{author}{Zhang, X.}, et~al., \bibinfo{year}{2025}.
\newblock \bibinfo{title}{Domain specialization as the key to make large language models disruptive: A comprehensive survey}.
\newblock \bibinfo{journal}{ACM Computing Surveys} \bibinfo{volume}{58}, \bibinfo{pages}{1--39}.
\bibitem[{Chkirbene et~al.(2024)Chkirbene, Hamila, Gouissem and Devrim}]{chkirbene2024large}
\bibinfo{author}{Chkirbene, Z.}, \bibinfo{author}{Hamila, R.}, \bibinfo{author}{Gouissem, A.}, \bibinfo{author}{Devrim, U.}, \bibinfo{year}{2024}.
\newblock \bibinfo{title}{Large language models (llm) in industry: A survey of applications, challenges, and trends}, in: \bibinfo{booktitle}{2024 IEEE 21st International Conference on Smart Communities: Improving Quality of Life using AI, Robotics and IoT (HONET)}, \bibinfo{organization}{IEEE}. pp. \bibinfo{pages}{229--234}.
\bibitem[{Zhu et~al.(2025)Zhu, Yuan, Wang, Liu, Liu, Deng, Chen, Liu, Dou and Wen}]{zhu2025large}
\bibinfo{author}{Zhu, Y.}, \bibinfo{author}{Yuan, H.}, \bibinfo{author}{Wang, S.}, \bibinfo{author}{Liu, J.}, \bibinfo{author}{Liu, W.}, \bibinfo{author}{Deng, C.}, \bibinfo{author}{Chen, H.}, \bibinfo{author}{Liu, Z.}, \bibinfo{author}{Dou, Z.}, \bibinfo{author}{Wen, J.R.}, \bibinfo{year}{2025}.
\newblock \bibinfo{title}{Large language models for information retrieval: A survey}.
\newblock \bibinfo{journal}{ACM Transactions on Information Systems} \bibinfo{volume}{44}, \bibinfo{pages}{1--54}.
\bibitem[{Su et~al.(2026)Su, Wang, Ji and Lee}]{su2026rc}
\bibinfo{author}{Su, H.}, \bibinfo{author}{Wang, R.}, \bibinfo{author}{Ji, D.Y.}, \bibinfo{author}{Lee, J.}, \bibinfo{year}{2026}.
\newblock \bibinfo{title}{Rc-rag: A reliability-centered retrieval-augmented llm framework for phm question answering}.
\newblock \bibinfo{journal}{IEEE Transactions on Reliability} \bibinfo{volume}{75}, \bibinfo{pages}{2159--2173}.
\newblock \DOIprefix\doi{10.1109/TR.2026.3702056}.
\bibitem[{Zhou et~al.(2025)Zhou, Liu, Li, Gu, Liu, Yang and Wong}]{zhou2025integrating}
\bibinfo{author}{Zhou, S.}, \bibinfo{author}{Liu, X.}, \bibinfo{author}{Li, D.}, \bibinfo{author}{Gu, T.}, \bibinfo{author}{Liu, K.}, \bibinfo{author}{Yang, Y.}, \bibinfo{author}{Wong, M.O.}, \bibinfo{year}{2025}.
\newblock \bibinfo{title}{Integrating domain-specific knowledge and fine-tuned general-purpose large language models for question-answering in construction engineering management}.
\newblock \bibinfo{journal}{Automation in Construction} \bibinfo{volume}{175}, \bibinfo{pages}{106206}.
\bibitem[{Zhang et~al.(2024)Zhang, Chen, Fang, Lu, Fangming, Zhang and Chen}]{zhang2024knowledgeable}
\bibinfo{author}{Zhang, Y.}, \bibinfo{author}{Chen, Z.}, \bibinfo{author}{Fang, Y.}, \bibinfo{author}{Lu, Y.}, \bibinfo{author}{Fangming, L.}, \bibinfo{author}{Zhang, W.}, \bibinfo{author}{Chen, H.}, \bibinfo{year}{2024}.
\newblock \bibinfo{title}{Knowledgeable preference alignment for llms in domain-specific question answering}, in: \bibinfo{booktitle}{Findings of the Association for Computational Linguistics: ACL 2024}, pp. \bibinfo{pages}{891--904}.
\bibitem[{Du et~al.(2025)Du, Yang, Xie, Dong, Zhang, Wang and Mo}]{du2025llm}
\bibinfo{author}{Du, K.}, \bibinfo{author}{Yang, B.}, \bibinfo{author}{Xie, K.}, \bibinfo{author}{Dong, N.}, \bibinfo{author}{Zhang, Z.}, \bibinfo{author}{Wang, S.}, \bibinfo{author}{Mo, F.}, \bibinfo{year}{2025}.
\newblock \bibinfo{title}{Llm-manuf: An integrated framework of fine-tuning large language models for intelligent decision-making in manufacturing}.
\newblock \bibinfo{journal}{Advanced Engineering Informatics} \bibinfo{volume}{65}, \bibinfo{pages}{103263}.
\bibitem[{Sun et~al.(2025)Sun, Zhao, Yang, Zhang and Huang}]{sun2025curriculum}
\bibinfo{author}{Sun, K.}, \bibinfo{author}{Zhao, Z.}, \bibinfo{author}{Yang, H.}, \bibinfo{author}{Zhang, J.}, \bibinfo{author}{Huang, G.Q.}, \bibinfo{year}{2025}.
\newblock \bibinfo{title}{Curriculum engineering: Structured learning for large language models (llms) through curriculum based retrieval}.
\newblock \bibinfo{journal}{IEEE Transactions on Industrial Informatics} .
\bibitem[{Peifeng et~al.(2024)Peifeng, Qian, Zhao and Tao}]{peifeng2024joint}
\bibinfo{author}{Peifeng, L.}, \bibinfo{author}{Qian, L.}, \bibinfo{author}{Zhao, X.}, \bibinfo{author}{Tao, B.}, \bibinfo{year}{2024}.
\newblock \bibinfo{title}{Joint knowledge graph and large language model for fault diagnosis and its application in aviation assembly}.
\newblock \bibinfo{journal}{IEEE Transactions on Industrial Informatics} \bibinfo{volume}{20}, \bibinfo{pages}{8160--8169}.
\bibitem[{Zhou et~al.(2024)Zhou, Li, Liu, Xu, Liu and Bao}]{zhou2024causalkgpt}
\bibinfo{author}{Zhou, B.}, \bibinfo{author}{Li, X.}, \bibinfo{author}{Liu, T.}, \bibinfo{author}{Xu, K.}, \bibinfo{author}{Liu, W.}, \bibinfo{author}{Bao, J.}, \bibinfo{year}{2024}.
\newblock \bibinfo{title}{Causalkgpt: Industrial structure causal knowledge-enhanced large language model for cause analysis of quality problems in aerospace product manufacturing}.
\newblock \bibinfo{journal}{Advanced Engineering Informatics} \bibinfo{volume}{59}, \bibinfo{pages}{102333}.
\bibitem[{Lee et~al.(2025)Lee, Kim, Kim, Lee and Ryu}]{lee2025chat}
\bibinfo{author}{Lee, J.}, \bibinfo{author}{Kim, J.Y.}, \bibinfo{author}{Kim, H.}, \bibinfo{author}{Lee, I.}, \bibinfo{author}{Ryu, S.}, \bibinfo{year}{2025}.
\newblock \bibinfo{title}{Im-chat: A multi-agent llm framework integrating tool-calling and diffusion modeling for knowledge transfer in injection molding industry}.
\newblock \bibinfo{journal}{Journal of Manufacturing Systems} \bibinfo{volume}{83}, \bibinfo{pages}{839--855}.
\bibitem[{Lee and Su(2024)}]{lee2024unified}
\bibinfo{author}{Lee, J.}, \bibinfo{author}{Su, H.}, \bibinfo{year}{2024}.
\newblock \bibinfo{title}{A unified industrial large knowledge model framework in industry 4.0 and smart manufacturing}.
\newblock \bibinfo{journal}{International Journal of AI for Materials and Design} \bibinfo{volume}{1}, \bibinfo{pages}{41--47}.
\bibitem[{Lewis et~al.(2020)Lewis, Perez, Piktus, Petroni, Karpukhin, Goyal, K{\"u}ttler, Lewis, Yih, Rockt{\"a}schel et~al.}]{lewis2020retrieval}
\bibinfo{author}{Lewis, P.}, \bibinfo{author}{Perez, E.}, \bibinfo{author}{Piktus, A.}, \bibinfo{author}{Petroni, F.}, \bibinfo{author}{Karpukhin, V.}, \bibinfo{author}{Goyal, N.}, \bibinfo{author}{K{\"u}ttler, H.}, \bibinfo{author}{Lewis, M.}, \bibinfo{author}{Yih, W.t.}, \bibinfo{author}{Rockt{\"a}schel, T.}, et~al., \bibinfo{year}{2020}.
\newblock \bibinfo{title}{Retrieval-augmented generation for knowledge-intensive nlp tasks}.
\newblock \bibinfo{journal}{Advances in neural information processing systems} \bibinfo{volume}{33}, \bibinfo{pages}{9459--9474}.
\bibitem[{Wang et~al.(2023)Wang, Yang and Wei}]{wang2023query2doc}
\bibinfo{author}{Wang, L.}, \bibinfo{author}{Yang, N.}, \bibinfo{author}{Wei, F.}, \bibinfo{year}{2023}.
\newblock \bibinfo{title}{Query2doc: Query expansion with large language models}, in: \bibinfo{booktitle}{Proceedings of the 2023 Conference on Empirical Methods in Natural Language Processing}, pp. \bibinfo{pages}{9414--9423}.
\bibitem[{Ma et~al.(2023)Ma, Gong, He, Zhao and Duan}]{ma2023query}
\bibinfo{author}{Ma, X.}, \bibinfo{author}{Gong, Y.}, \bibinfo{author}{He, P.}, \bibinfo{author}{Zhao, H.}, \bibinfo{author}{Duan, N.}, \bibinfo{year}{2023}.
\newblock \bibinfo{title}{Query rewriting in retrieval-augmented large language models}, in: \bibinfo{booktitle}{Proceedings of the 2023 Conference on Empirical Methods in Natural Language Processing}, pp. \bibinfo{pages}{5303--5315}.
\bibitem[{Yu et~al.(2024)Yu, Ping, Liu, Wang, You, Zhang, Shoeybi and Catanzaro}]{yu2024rankrag}
\bibinfo{author}{Yu, Y.}, \bibinfo{author}{Ping, W.}, \bibinfo{author}{Liu, Z.}, \bibinfo{author}{Wang, B.}, \bibinfo{author}{You, J.}, \bibinfo{author}{Zhang, C.}, \bibinfo{author}{Shoeybi, M.}, \bibinfo{author}{Catanzaro, B.}, \bibinfo{year}{2024}.
\newblock \bibinfo{title}{Rankrag: Unifying context ranking with retrieval-augmented generation in llms}.
\newblock \bibinfo{journal}{Advances in Neural Information Processing Systems} \bibinfo{volume}{37}, \bibinfo{pages}{121156--121184}.
\bibitem[{Xu et~al.(2024)Xu, Shi and Choi}]{xu2024recomp}
\bibinfo{author}{Xu, F.}, \bibinfo{author}{Shi, W.}, \bibinfo{author}{Choi, E.}, \bibinfo{year}{2024}.
\newblock \bibinfo{title}{Recomp: Improving retrieval-augmented lms with context compression and selective augmentation}, in: \bibinfo{booktitle}{The Twelfth International Conference on Learning Representations}.
\bibitem[{Wang et~al.(2024)Wang, Li, Jiang, Tian, Wang, Luo, Tang, Cheng, Zhao and Gao}]{wang2024blendfilter}
\bibinfo{author}{Wang, H.}, \bibinfo{author}{Li, R.}, \bibinfo{author}{Jiang, H.}, \bibinfo{author}{Tian, J.}, \bibinfo{author}{Wang, Z.}, \bibinfo{author}{Luo, C.}, \bibinfo{author}{Tang, X.}, \bibinfo{author}{Cheng, M.X.}, \bibinfo{author}{Zhao, T.}, \bibinfo{author}{Gao, J.}, \bibinfo{year}{2024}.
\newblock \bibinfo{title}{Blendfilter: Advancing retrieval-augmented large language models via query generation blending and knowledge filtering}, in: \bibinfo{booktitle}{Proceedings of the 2024 Conference on Empirical Methods in Natural Language Processing}, pp. \bibinfo{pages}{1009--1025}.
\bibitem[{Sun et~al.(2025)Sun, Han, Zhao and Huang}]{sun2025enhancing}
\bibinfo{author}{Sun, K.}, \bibinfo{author}{Han, Y.}, \bibinfo{author}{Zhao, Z.}, \bibinfo{author}{Huang, G.Q.}, \bibinfo{year}{2025}.
\newblock \bibinfo{title}{Enhancing large language models for fashion smart manufacturing via dynamic collaborative routing-based retrieval reranking}.
\newblock \bibinfo{journal}{IEEE Transactions on Cybernetics} .
\bibitem[{Wan et~al.(2025)Wan, Chen, Liu, Chen and Packianather}]{wan2025empowering}
\bibinfo{author}{Wan, Y.}, \bibinfo{author}{Chen, Z.}, \bibinfo{author}{Liu, Y.}, \bibinfo{author}{Chen, C.}, \bibinfo{author}{Packianather, M.}, \bibinfo{year}{2025}.
\newblock \bibinfo{title}{Empowering llms by hybrid retrieval-augmented generation for domain-centric q\&a in smart manufacturing}.
\newblock \bibinfo{journal}{Advanced Engineering Informatics} \bibinfo{volume}{65}, \bibinfo{pages}{103212}.
\bibitem[{Xie et~al.(2025)Xie, Tang, Gu and Cui}]{xie2025intelligent}
\bibinfo{author}{Xie, X.}, \bibinfo{author}{Tang, X.}, \bibinfo{author}{Gu, S.}, \bibinfo{author}{Cui, L.}, \bibinfo{year}{2025}.
\newblock \bibinfo{title}{An intelligent guided troubleshooting method for aircraft based on hybirdrag}.
\newblock \bibinfo{journal}{Scientific Reports} \bibinfo{volume}{15}, \bibinfo{pages}{17752}.
\bibitem[{Wang et~al.(2026)Wang, Chai, Xu, Adil and Qiu}]{wang2026cp}
\bibinfo{author}{Wang, C.}, \bibinfo{author}{Chai, S.}, \bibinfo{author}{Xu, T.}, \bibinfo{author}{Adil, M.}, \bibinfo{author}{Qiu, T.}, \bibinfo{year}{2026}.
\newblock \bibinfo{title}{Cp-rag: Mitigating distracting content in retrieval-augmented generation for industrial knowledge question answering}.
\newblock \bibinfo{journal}{IEEE Internet of Things Journal} .
\bibitem[{Arazzi et~al.(2025)Arazzi, Marconi~Sciarroni, Nocera and Storti}]{arazzi2025rag}
\bibinfo{author}{Arazzi, M.}, \bibinfo{author}{Marconi~Sciarroni, M.}, \bibinfo{author}{Nocera, A.}, \bibinfo{author}{Storti, E.}, \bibinfo{year}{2025}.
\newblock \bibinfo{title}{Rag-ioe: Iot context-aware information retrieval with large language models in industry 5.0}.
\newblock \bibinfo{journal}{ACM Transactions on Internet of Things} \bibinfo{volume}{6}, \bibinfo{pages}{1--31}.
\bibitem[{Zhou et~al.(2026)Zhou, Li, Liu, Yang, Xiong and Hou}]{zhou2026llm}
\bibinfo{author}{Zhou, X.}, \bibinfo{author}{Li, S.}, \bibinfo{author}{Liu, Y.}, \bibinfo{author}{Yang, W.}, \bibinfo{author}{Xiong, C.}, \bibinfo{author}{Hou, L.}, \bibinfo{year}{2026}.
\newblock \bibinfo{title}{Llm-based domain-specific knowledge graph construction and hybrid retrieval-augmented generation}.
\newblock \bibinfo{journal}{Journal of Manufacturing Systems} \bibinfo{volume}{86}, \bibinfo{pages}{1022--1038}.
\bibitem[{Ren et~al.(2025)Ren, Liu, Ji and Xu}]{ren2025ai}
\bibinfo{author}{Ren, Y.}, \bibinfo{author}{Liu, Y.}, \bibinfo{author}{Ji, T.}, \bibinfo{author}{Xu, X.}, \bibinfo{year}{2025}.
\newblock \bibinfo{title}{Ai agents and agentic ai--navigating a plethora of concepts for future manufacturing}.
\newblock \bibinfo{journal}{Journal of Manufacturing Systems} \bibinfo{volume}{83}, \bibinfo{pages}{126--133}.
\bibitem[{Li et~al.(2026)Li, Zhou, Li, Qu, Yang and Jiang}]{li2026a4ps}
\bibinfo{author}{Li, M.}, \bibinfo{author}{Zhou, Q.}, \bibinfo{author}{Li, W.}, \bibinfo{author}{Qu, T.}, \bibinfo{author}{Yang, M.}, \bibinfo{author}{Jiang, P.}, \bibinfo{year}{2026}.
\newblock \bibinfo{title}{A4ps: Agentic ai-assisted advanced planning and scheduling with large language models for smart manufacturing}.
\newblock \bibinfo{journal}{Journal of Manufacturing Systems} \bibinfo{volume}{85}, \bibinfo{pages}{207--226}.
\bibitem[{Su and Lee(2024)}]{su2024machine}
\bibinfo{author}{Su, H.}, \bibinfo{author}{Lee, J.}, \bibinfo{year}{2024}.
\newblock \bibinfo{title}{Machine learning approaches for diagnostics and prognostics of industrial systems using open source data from phm data challenges: A review}.
\newblock \bibinfo{journal}{International Journal of Prognostics and Health Management} \bibinfo{volume}{15}.
\bibitem[{Huang et~al.(2026)Huang, Su, Cui, Lee, Gao, Hu, Lee and Yeong}]{huang2026bioprint}
\bibinfo{author}{Huang, X.}, \bibinfo{author}{Su, H.}, \bibinfo{author}{Cui, Z.}, \bibinfo{author}{Lee, J.M.}, \bibinfo{author}{Gao, X.}, \bibinfo{author}{Hu, R.}, \bibinfo{author}{Lee, J.}, \bibinfo{author}{Yeong, W.Y.}, \bibinfo{year}{2026}.
\newblock \bibinfo{title}{Bioprint-lkm: An evidence-grounded large knowledge model for bioprinting knowledge retrieval and parameter initialization}.
\newblock \bibinfo{journal}{International Journal of Bioprinting} \bibinfo{volume}{12}, \bibinfo{pages}{026110094}.
\newblock \DOIprefix\doi{https://doi.org/10.36922/IJB026110094}.
\bibitem[{Omrani et~al.(2024)Omrani, Hosseini, Hooshanfar, Ebrahimian, Toosi and Akhaee}]{omrani2024hybrid}
\bibinfo{author}{Omrani, P.}, \bibinfo{author}{Hosseini, A.}, \bibinfo{author}{Hooshanfar, K.}, \bibinfo{author}{Ebrahimian, Z.}, \bibinfo{author}{Toosi, R.}, \bibinfo{author}{Akhaee, M.A.}, \bibinfo{year}{2024}.
\newblock \bibinfo{title}{Hybrid retrieval-augmented generation approach for llms query response enhancement}, in: \bibinfo{booktitle}{2024 10th International Conference on Web Research (ICWR)}, \bibinfo{organization}{IEEE}. pp. \bibinfo{pages}{22--26}.
\bibitem[{Chen et~al.(2024)Chen, Gao, Song and Tan}]{chen2024hiqa}
\bibinfo{author}{Chen, X.}, \bibinfo{author}{Gao, P.}, \bibinfo{author}{Song, J.}, \bibinfo{author}{Tan, X.}, \bibinfo{year}{2024}.
\newblock \bibinfo{title}{Hiqa: A hierarchical contextual augmentation rag for multi-documents qa}.
\newblock \bibinfo{journal}{arXiv preprint arXiv:2402.01767} .
\bibitem[{Lee and Su(2025)}]{lee2025agentic}
\bibinfo{author}{Lee, J.}, \bibinfo{author}{Su, H.}, \bibinfo{year}{2025}.
\newblock \bibinfo{title}{Agentic ai for smart manufacturing}.
\newblock \bibinfo{journal}{Manufacturing Letters} \bibinfo{volume}{46}, \bibinfo{pages}{92--96}.
\bibitem[{Blecher et~al.(2024)Blecher, Cucurull, Scialom and Stojnic}]{blecher2023nougat}
\bibinfo{author}{Blecher, L.}, \bibinfo{author}{Cucurull, G.}, \bibinfo{author}{Scialom, T.}, \bibinfo{author}{Stojnic, R.}, \bibinfo{year}{2024}.
\newblock \bibinfo{title}{Nougat: Neural optical understanding for academic documents}, in: \bibinfo{booktitle}{The Twelfth International Conference on Learning Representations}.

\end{thebibliography}



\end{document}